\documentclass[aps,10pt,onecolumn,prx,superscriptaddress,longbibliography,nofootinbib]{revtex4-2}

\usepackage[T1]{fontenc}
\usepackage[utf8]{inputenc}
\usepackage{lmodern}
\usepackage{amsmath,amssymb,amsthm,mathtools}
\usepackage{array}[=2016-10-06]
\usepackage{booktabs}
\usepackage{graphicx}
\usepackage{microtype}
\usepackage{xcolor}
\definecolor{linkblue}{rgb}{0.08,0.28,0.56}
\definecolor{protframe}{RGB}{32,74,114}
\definecolor{protbg}{RGB}{246,249,252}
\usepackage[colorlinks=true,citecolor=linkblue,linkcolor=linkblue,urlcolor=linkblue,
  pdftitle={Device-Independent Conference Key Agreement via Tripartite Routed Bell Tests},
  pdfauthor={Xin Kuang, Xingyuan Bu, Yuqian Zhou, Yi-Zheng Zhen, and Yunguang Han}]{hyperref}
\setcitestyle{super,sort&compress}
\graphicspath{{figures/}}

\newtheorem{theorem}{Theorem}
\newtheorem{proposition}{Proposition}
\newtheorem{lemma}{Lemma}
\newtheorem{definition}{Definition}
\newtheorem{remark}{Remark}

\newsavebox{\protboxcontent}
\newenvironment{protocolbox}[1]{%
  \begin{figure}[t]
  \newcommand{\protboxtitle}{#1}%
  \begin{lrbox}{\protboxcontent}%
  \begin{minipage}{0.94\linewidth}\small\raggedbottom
  {\centering\textbf{\protboxtitle}\par}%
  \vspace{2pt}\hrule height 0.5pt\vspace{5pt}%
}{%
  \end{minipage}%
  \end{lrbox}%
  \centering
  \fcolorbox{protframe}{protbg}{\setlength{\fboxsep}{8pt}\usebox{\protboxcontent}}%
  \end{figure}
}

\newcommand{\rPCHSH}{\mathrm{rPCHSH}}
\newcommand{\rPhase}{\mathrm{rPhase}}
\newcommand{\rHybrid}{\mathrm{rHybrid}}
\newcommand{\Tr}{\operatorname{Tr}}
\newcommand{\id}{\mathbb{I}}
\newcommand{\ket}[1]{\lvert #1\rangle}
\newcommand{\bra}[1]{\langle #1\rvert}
\newcommand{\hbin}{h_{\mathrm{bin}}}
\newcommand{\EC}{\ell_{\mathrm{EC}}}
\newcommand{\perpout}{{\mathord{\perp}}}

\begin{document}

\title{Device-Independent Conference Key Agreement via Tripartite Routed Bell Tests}

\author{Xin Kuang}
\affiliation{College of Computer Science and Technology, Nanjing University of Aeronautics and Astronautics, Nanjing 211106, China}

\author{Xingyuan Bu}
\affiliation{College of Computer Science and Technology, Nanjing University of Aeronautics and Astronautics, Nanjing 211106, China}

\author{Yuqian Zhou}
\affiliation{College of Computer Science and Technology, Nanjing University of Aeronautics and Astronautics, Nanjing 211106, China}

\author{Yi-Zheng Zhen}
\affiliation{Hefei National Research Center for Physical Sciences at the Microscale and School of Physical Sciences, University of Science and Technology of China, Hefei 230026, China}
\affiliation{Shanghai Research Center for Quantum Science and CAS Center for Excellence in Quantum Information and Quantum Physics, University of Science and Technology of China, Shanghai 201315, China}
\affiliation{Hefei National Laboratory, University of Science and Technology of China, Hefei 230088, China}

\author{Yunguang Han}
\email{hanyunguang@nuaa.edu.cn}
\affiliation{College of Computer Science and Technology, Nanjing University of Aeronautics and Astronautics, Nanjing 211106, China}

\begin{abstract}
Channel loss hinders device-independent conference key agreement, where secrecy relies on joint correlations while each receiver decodes independently. We study tripartite routed Bell tests with Alice at a fixed station and an independent common switch directing Bob's and Charlie's systems to nearby or lossy, erasure-retaining remote stations. Under asymptotic i.i.d.\ collective attacks and fixed-record one-way post-processing from Alice, ideal Greenberger--Horne--Zeilinger correlations and maximal nearby Bell violation fix the exact key rate of phase and hybrid protocols. The resulting symmetric threshold near $61.8\%$ reflects the differing loss scaling of joint phase detection and independent decoding. Under source noise and imperfect nearby detection, an explicit attack reproduces the hybrid protocol's complete Bell-nonlocal remote data yet rules out positive remote-only key. Adding nearby data certifies positive key via verified dual bounds, with this separation also holding over a distinct continuous nonideal region. Short-range quantum strategies simulating either receiver preclude positive key.
\end{abstract}

\maketitle

\section{Introduction}\label{sec:introduction}

Conference key agreement distributes an identical secret key among three or more users across a quantum network~\cite{ChenLo2005,Epping2017,Murta2020}, and its device-independent (DI) realization certifies security directly from observed input--output correlations without trusting the internal operation of the devices~\cite{Bell1964,Brunner2014,Ekert1991,MayersYao1998,Acin2007,Primaatmaja2023}. Existing device-independent conference key agreement (DICKA) protocols rely on multipartite Bell tests and Greenberger--Horne--Zeilinger (GHZ) correlations~\cite{Ribeiro2018,HolzComment2019,RibeiroReply2019,Holz2020,Grasselli2021,Grasselli2023}, although genuine multipartite entanglement is not always strictly necessary~\cite{Carrara2021,Wooltorton2025}. Recent protocols further broaden this landscape through asymmetric parity-CHSH inequalities~\cite{Ishihara2026}, alternative multipartite resources such as balanced Dicke states using two-body correlators~\cite{IshiharaTakeoka2026}, and parity-extended nonlocal games~\cite{Chakraborty2026}. Because DICKA is a network task~\cite{Kimble2008,Wehner2018}, transmission losses rapidly reduce remote detection efficiencies and introduce link asymmetries: discarding undetected rounds opens the detection loophole~\cite{Pearle1970,ClauserHorne1974,MassarPironio2003}, while closing it without high-dimensional systems, specialized Bell inequalities, or heralded entanglement distribution remains demanding~\cite{Vertesi2010,Pal2012,Ishihara2025,Alwehaibi2026}.

Routed Bell tests mitigate this loss asymmetry by alternating high-efficiency nearby (short-path) test rounds with lossier remote (long-path) rounds~\cite{Chaturvedi2024,Lobo2024,Sekatski2025}. Because the source and Alice's fixed station receive no route information before Alice outputs, strong nearby Bell violations constrain the same preparation and Alice measurements that generate the remote data. In bipartite device-independent quantum key distribution (DIQKD), local and routed Bell tests lower remote detection thresholds across CHSH, BB84, and combined protocols while highlighting sensitivity to nearby imperfections~\cite{Lim2013,TanWolf2024,LeRoy2025}, and recent extensions generalize routed DIQKD to multiple switches and local test stations for two-party key distribution~\cite{Kossmann2025}. Bipartite routed analyses also clarified that excluding source-predetermined outputs~\cite{Chaturvedi2024} does not guarantee long-range quantum resources; instead, short-range quantum (SRQ) correlations~\cite{Lobo2024} (generated by an input-independent parent measurement near the source followed only by classical remote post-processing) capture the relevant classical-remote boundary and preclude secret key in bipartite routed DIQKD~\cite{LeRoy2025}.

Extending routed cryptography to conference key agreement introduces a structural tension absent from two-party links. In tripartite DICKA, certifying secrecy relies on joint phase correlations combining both remote receivers' outcomes, whereas key recovery requires Bob and Charlie to decode Alice's key bit independently from their own retained records and Alice's public messages. Simultaneously, an eavesdropper may act jointly on both remote subsystems before the remote settings are chosen. The central question for routed conference key agreement is therefore whether nearby observations can strictly convert an insecure complete remote behavior into a certifiably secure conference key, and how the interplay between joint phase testing and independent decoding governs the loss scaling and protocol design.

We study this question across a unified family of three tripartite routed protocols ($\rPCHSH$, $\rPhase$, and $\rHybrid$) sharing a nearby parity-CHSH test and explicit ternary remote erasure recording under one-way post-processing from Alice. Our analysis yields three main results. First, in the ideal limit, we derive the exact conference-key rate of $\rPhase$ and $\rHybrid$ with a matching coherent-erasure attack. The resulting rate shows how quadratic joint phase detection competes with linear single-receiver decoding to set a golden-ratio remote threshold and a crossover above which direct tripartite routing beats time-shared bipartite routed links. Second, under source noise and imperfect nearby detection, we prove a strict security separation for fixed complete remote data. An explicit physical attack reproduces the complete Bell-nonlocal remote behavior of $\rHybrid$ yet forces the remote-only one-way rate to zero, whereas adding nearby data certifies a positive rate via Brown--Fawzi--Fawzi (BFF) dual bounds; the same separation persists over a distinct continuous nonideal region. Third, we prove via receiver simulation that tripartite (and single-receiver partial) SRQ correlations preclude positive conference key, identify the tripartite phase correlators that block route-selective dephasing, and evaluate protocol trade-offs across erasure recording, source noise, and detector losses, including imperfect detection at Alice.

The remainder of the paper is organized as follows. Section~\ref{sec:framework} defines the tripartite routed architecture, proves the SRQ security obstruction, and sets out the security conventions and key-rate definitions. Section~\ref{sec:protocols} specifies the noisy-GHZ target model and derives the analytical calibration bound and exact ideal conference-key rate. Section~\ref{sec:results} establishes the nonideal security separation, isolates the role of tripartite phase correlations, and compares protocol performance across loss, noise, and erasure-recording regimes. Section~\ref{sec:discussion} summarizes our conclusions and open questions, while Appendices~\ref{app:ternary}--\ref{app:attack} provide complete proofs, numerical certification details, and the explicit remote-only attack constructions.

\section{Routed Scenario and Security Framework}\label{sec:framework}

We work in a device-independent setting without assuming any specific state or measurement implementation. This section introduces the tripartite routed protocol family, establishes the SRQ security obstruction, and defines the asymptotic security setting and key-rate quantities.

\subsection{Routed architecture and protocols}\label{sec:protocol-family}

Our construction extends the bipartite routed Bell architecture~\cite{Chaturvedi2024,Lobo2024,LeRoy2025}, in which Alice measures at a fixed station while an independent public switch $r\in\{S,L\}$ directs the remaining systems either to nearby test stations or to lossier remote stations. Because the source and Alice's device cannot adapt to the route before Alice outputs, nearby observations constrain the same source preparation and Alice measurements used on the remote branch. Whereas bipartite routed DIQKD contrasts remote CHSH, BB84, and combined measurements against a single receiver~\cite{LeRoy2025}, our tripartite family maintains the analogous contrast (tilted parity-CHSH, direct phase, and hybrid remote tests) while allowing joint eavesdropping on Bob's and Charlie's remote systems and requiring both users to decode the common key independently.

\begin{figure}[t]
 \centering
 \includegraphics[width=0.72\linewidth]{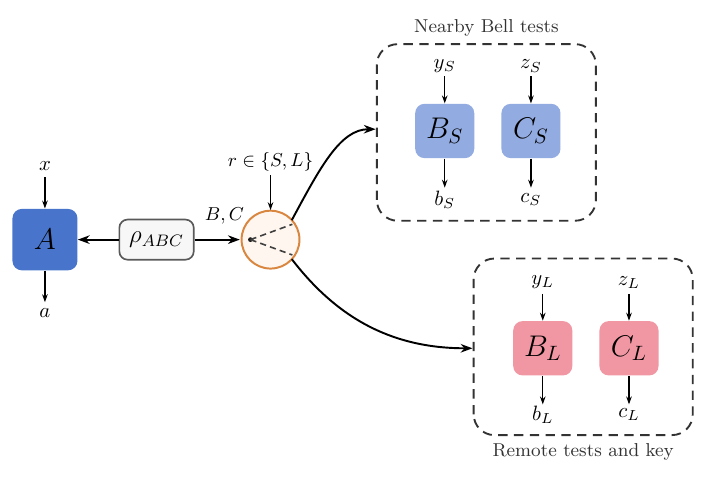}
 \caption{\textbf{Tripartite routed Bell architecture for conference key agreement.} An untrusted source distributes one system to Alice's fixed station $A$ (input $x$, binary outcome $a$) and two systems ($B,C$) to a common public switch controlled by an independent route variable $r\in\{S,L\}$. Alice's device receives no route information before her outcome is fixed. Selecting $r=S$ routes both systems together to nearby test stations $(B_S,C_S)$ for high-efficiency parity-CHSH calibration with inputs $(y_S,z_S)$ and binary outcomes $(b_S,c_S)$ (nondetections mapped to $+1$). Selecting $r=L$ directs both systems over longer, lossier links to remote stations $(B_L,C_L)$ for testing and conference-key generation with inputs $(y_L,z_L)$ and ternary outcomes $(b_L,c_L)\in\{+1,-1,\perpout\}$ that retain nondetections as explicit erasures.}
 \label{fig:architecture}
\end{figure}

Figure~\ref{fig:architecture} depicts the tripartite routed scenario. In each round, an untrusted source sends one subsystem to Alice and two subsystems to a common public switch $r\in\{S,L\}$ directing both systems together either to $(B_S,C_S)$ or to $(B_L,C_L)$; Bob and Charlie cannot enter mixed branches in the same round. We denote the routed behavior by $\mathbf{P}=(P_S,P_L)$, with conditional probabilities $P_r(a,b,c\vert x,y,z)$. Alice chooses $x\in\{0,1\}$ (measurements $A_0,A_1$), while Bob and Charlie apply measurements $B_y^r$ and $C_z^r$ on branch $r$.

Table~\ref{tab:protocol-family} summarizes the three protocol variants. All three share the same nearby parity-CHSH inputs $(x,y,z)\in\{0,1\}\times\{0,1\}\times\{0\}$ and designate $(x,y,z)=(0,2,1)$ on the remote branch for key generation. On the remote branch, $\rPCHSH$ adds tilted parity-test inputs $y\in\{0,1\}$ with $z=0$; $\rPhase$ adds the direct phase-test input $y=3$ with $z=0$; and $\rHybrid$ includes both test families. Alice and the nearby stations output binary values $\{+1,-1\}$ (mapping nondetections via $\perpout\mapsto +1$), whereas both remote stations preserve the ternary alphabet $\{+1,-1,\perpout\}$ across all test and key inputs~\cite{LeRoy2025}, without discarding or postselecting remote key rounds. The full operational steps and post-processing rules are summarized in the Protocol Box.

\begin{table}[b]
\caption{Tripartite routed protocol family and recording conventions. All three protocols share Alice's binary inputs $x\in\{0,1\}$, the nearby parity-CHSH test ($y\in\{0,1\}$, $z=0$), and the remote key-generation inputs $(x,y,z)=(0,2,1)$ (honest target $ZZZ$). Alice and both nearby stations map nondetections to $+1$ (binary $\{+1,-1\}$), whereas both remote stations retain explicit erasure outcomes (ternary $\{+1,-1,\perpout\}$) across all inputs. Parenthetical bases indicate the honest noisy-GHZ targets of Sec.~\ref{sec:honest-target}.}
\label{tab:protocol-family}
\begin{ruledtabular}
\begin{tabular}{lcccc}
Protocol & Bob's inputs $y$ & Charlie's inputs $z$ & Remote probabilities & Remote test role (honest target)\\
\hline
$\rPCHSH$ & $\{0,1,2\}$ & $\{0,1\}$ & $216$ & Tilted parity-CHSH ($y=0,1$: tilted $Z/X$)\\
$\rPhase$ & $\{2,3\}$ & $\{0,1\}$ & $144$ & Direct phase parity ($y=3,z=0$: $XXX$)\\
$\rHybrid$ & $\{0,1,2,3\}$ & $\{0,1\}$ & $288$ & Both tilted parity-CHSH and $XXX$ phase tests
\end{tabular}
\end{ruledtabular}
\end{table}

\begin{protocolbox}{Unified Tripartite Routed DICKA Protocol}

\textbf{Recording convention.}
Alice and the nearby stations $(B_S,C_S)$ output binary values in $\{+1,-1\}$ ($\perpout\mapsto +1$). The remote stations $(B_L,C_L)$ output ternary values in $\{+1,-1,\perpout\}$ for all inputs without discarding nondetections.

\begin{enumerate}
\item \textbf{Measurement rounds ($i=1,\dots,n$):}
\begin{enumerate}
  \item \textit{Distribution and common routing.} The source sends one system to Alice and two systems to the switch. An independent route $r_i\in\{S,L\}$ ($\Pr[r_i=S]=\mu$) directs both systems together to $(B_S,C_S)$ or $(B_L,C_L)$. Alice receives no route information before her outcome $a_i$ is fixed.
  \item \textit{Measurements.} Alice selects $x_i\in\{0,1\}$. On $r_i=S$, Bob selects $y_i\in\{0,1\}$ and Charlie sets $z_i=0$. On $r_i=L$, Bob and Charlie select inputs from Table~\ref{tab:protocol-family}; rounds with $(x_i,y_i,z_i)=(0,2,1)$ generate raw key data, while the remaining remote inputs serve as test rounds.
\end{enumerate}

\item \textbf{Post-processing:}
\begin{enumerate}
  \item \textit{Parameter estimation.} After outcomes are recorded, the parties announce routes and inputs, disclose all nearby rounds, all remote test rounds, and a random sample of remote key rounds, and abort unless the observed statistics satisfy specified acceptance criteria.
  \item \textit{Fixed raw records and one-way distillation from Alice.} The unrevealed key rounds at $(0,2,1)$ fix Alice's binary string and Bob's and Charlie's separate ternary records, with no detection-based round selection by the receivers. Using only public messages sent by Alice (allowing arbitrary stochastic or blockwise preprocessing by Alice, with no feedback from Bob or Charlie), Alice sends a single error-correction syndrome decodable independently by Bob and by Charlie, followed by privacy amplification.
\end{enumerate}
\end{enumerate}
\end{protocolbox}

\subsection{Tripartite short-range quantum correlations}\label{sec:srq}

A strong nearby Bell violation does not by itself verify that quantum systems reach the remote stations. Because the switch sits close to the source, an adversary can intercept Bob's and Charlie's systems whenever $r=L$ is chosen, perform a joint quantum measurement near the source, and forward only classical outcomes to both remote stations while leaving the nearby branch maximally quantum. This physical picture defines tripartite short-range quantum (SRQ) correlations~\cite{Lobo2024}, which strictly generalize source-predetermined models~\cite{Chaturvedi2024} by permitting arbitrary short-range quantum processing prior to classical remote responses.

\begin{definition}[Tripartite SRQ behavior]\label{def:srq}
A tripartite routed behavior $\mathbf{P}=(P_S,P_L)$ is SRQ-compatible if there exist a single pre-route state $\rho_{ABC}$ on separable local Hilbert spaces, route-blind binary measurements $\{A_{a\vert x}\}$ for Alice, binary nearby measurements $\{B^S_{b\vert y}\}$ and $\{C^S_{c\vert z}\}$, and an input-independent parent POVM $\{N_\omega\}$ acting jointly on $BC$, together with classical response distributions $p_B(b\vert y,\omega)$ and $p_C(c\vert z,\omega)$ on $\{+1,-1,\perpout\}$, such that
\begin{align}
 P_S(a,b,c\vert x,y,z)&=\Tr\!\left[(A_{a\vert x}\otimes B^S_{b\vert y}\otimes C^S_{c\vert z})\rho_{ABC}\right],\label{eq:srq-short}\\
 P_L(a,b,c\vert x,y,z)&=\sum_\omega\Tr\!\left[(A_{a\vert x}\otimes N_\omega)\rho_{ABC}\right]p_B(b\vert y,\omega)p_C(c\vert z,\omega).\label{eq:srq-long}
\end{align}
\end{definition}

Because $\{N_\omega\}$ does not depend on the remote inputs $(y,z)$, it can be executed near the source before Bob and Charlie choose their settings, sending only the classical label $\omega$ across the lossy channels. Note that a local model for $P_L$ alone does not establish SRQ compatibility, because the same state $\rho_{ABC}$ and Alice measurements must simultaneously reproduce $P_S$.

This operational structure links SRQ directly to conference-key security. In any SRQ realization, Eve can retain $\omega$ and locally sample a synthetic key record from $p_B(\cdot\vert 2,\omega)$ (or $p_C(\cdot\vert 1,\omega)$) whose joint distribution with Alice's key bit matches Bob's (or Charlie's) ternary record identically. Under one-way post-processing from Alice, Eve can execute that receiver's decoder on her simulated record and Alice's public transcript to recover the identical secret key.

\begin{proposition}[SRQ obstruction to conference-key certification]\label{prop:srq-obstruction}
In the asymptotic i.i.d.\ collective-attack setting with the fixed ternary raw records at $(0,2,1)$ and one-way post-processing from Alice (Sec.~\ref{sec:security-model}, including arbitrary stochastic or blockwise preprocessing by Alice), no SRQ-compatible tripartite routed behavior can guarantee a positive conference-key rate.
\end{proposition}

Appendix~\ref{app:srq} proves Proposition~\ref{prop:srq-obstruction} via a general receiver-simulation converse (Lemma~\ref{lem:receiver-simulation}) accounting for disclosed i.i.d.\ test records and Alice's preprocessing. Notably, the proof immediately implies an even stronger multipartite obstruction for \emph{partial-SRQ} strategies: if \emph{either} Bob \emph{or} Charlie alone is simulated by a short-range parent measurement and classical response, the conference-key rate vanishes identically even when the other remote receiver shares arbitrary long-range quantum entanglement with Alice. Excluding both full and single-receiver SRQ models is therefore necessary for conference-key security. On the remote branch alone, excluding local models is likewise insufficient: Sec.~\ref{sec:routing-secrecy} shows that a Bell-nonlocal remote behavior can still admit a receiver-simulating attack forcing $K_{\mathrm{remote}}^\rightarrow=0$. Closed-form SRQ tradeoff bounds for binary-coarse-grained parity scores are accordingly placed in Appendix~\ref{app:srq-witness} (Theorem~\ref{thm:srq-tradeoff} and Fig.~\ref{fig:si-srq-tradeoff}) as auxiliary diagnostics; as shown in Remark~\ref{rem:srq-tightness}, those binary bounds are saturated by an effectively bipartite Bell-pair strategy and do not enter our entropy certification.

\subsection{Security setting and key-rate definitions}\label{sec:security-model}

Throughout this work we consider the asymptotic i.i.d.\ regime under collective attacks, treating the observed behavior $\mathcal{D}$ (either routed $\mathbf{P}=(P_S,P_L)$ or remote-only $P_L$) as known from parameter estimation. Within each round, Eve may hold an arbitrary purification of the untrusted source state, act jointly on Bob's and Charlie's remote subsystems, and store her quantum side information $E$ for a collective measurement after public communication. As summarized in the Protocol Box, the device-independent assumptions consist strictly of: (i) i.i.d.\ rounds and collective attacks; (ii) route selection independent of the source and devices, with Alice's device route-blind before outputting; and (iii) fixed ternary remote raw records at $(0,2,1)$ with key-distillation messages sent solely by Alice (one-way post-processing from Alice) and no detection-based round selection by the receivers. For brevity, we refer to this operational class below as the \emph{fixed-record one-way setting}. The noisy GHZ state and detector efficiencies introduced in Sec.~\ref{sec:protocols} serve solely as an honest target model generating comparison data, never as trusted assumptions imposed on Eve.

All secret-key rates and entropy bounds are expressed in \emph{bits per attempted remote key round} (including nondetections) and are understood to be nonnegative, vanishing whenever a stated difference is nonpositive. To separate exact information-theoretic benchmarks from numerical lower bounds and explicit attacks, we define the worst-case device-independent conditional entropy and the one-way direct-reconciliation cost~\cite{DevetakWinter2005,Ribeiro2018,SlepianWolf1973} for an observed data set $\mathcal{D}$ as
\begin{equation}
 H_{\mathrm{DI}}(\mathcal{D}):=\inf_{\mathcal{Q}\sim\mathcal{D}} H_{\mathcal{Q}}(A_0\vert E),
 \qquad
 \EC(\mathcal{D}):=\max\!\left\{H(A_0\vert B_2^L),\,H(A_0\vert C_1^L)\right\},
 \label{eq:hdi-ec}
\end{equation}
where the infimum runs over all compatible quantum realizations $\mathcal{Q}$ on separable local Hilbert spaces reproducing $\mathcal{D}$, and the maximum reflects that a single one-way error-correction syndrome from Alice must be decodable independently by Bob from $B_2^L$ and by Charlie from $C_1^L$. Writing $K^\rightarrow(\mathcal{D})$ for the largest asymptotic conference-key rate guaranteed uniformly over all compatible realizations in the fixed-record one-way setting (allowing arbitrary Alice preprocessing; formal definition in Appendix~\ref{app:receiver-sim}), any valid certified entropy lower bound $H_{\mathrm{cert}}(A_0\vert E)\le H_{\mathrm{DI}}(\mathcal{D})$ yields the nested chain
\begin{equation}
 K_{\mathrm{cert}}:=H_{\mathrm{cert}}(A_0\vert E)-\EC(\mathcal{D})
 \;\le\;
 K_{\mathrm{DW}}(\mathcal{D}):=H_{\mathrm{DI}}(\mathcal{D})-\EC(\mathcal{D})
 \;\le\;
 K^\rightarrow(\mathcal{D}).
 \label{eq:rate-chain}
\end{equation}
In particular, $K_{\mathrm{cert}}=0$ indicates only that the chosen bound fails to certify positivity, whereas proving $K^\rightarrow(\mathcal{D})=0$ or exact equality $K^\rightarrow(\mathcal{D})=K_{\mathrm{DW}}(\mathcal{D})$ requires an explicit attack and converse. We write $K_{\mathrm{remote}}^\rightarrow$ and $K_{\mathrm{routed}}^\rightarrow$ when comparing remote-only ($P_L$) and routed ($\mathbf{P}$) observations for the same target.

We bound $H_{\mathrm{DI}}(\mathcal{D})$ by two complementary tools: a closed-form entropic uncertainty relation calibrated by the nearby parity-CHSH score (exact in the ideal limit, Sec.~\ref{sec:ideal-rates}), and Level-2 composite BFF moment relaxations in the Navascu\'es--Pironio--Ac\'in (NPA) hierarchy~\cite{Brown2021,Brown2024,NPA2007,NPA2008,Pironio2010}, building on semidefinite-programming (SDP) methods for full-statistics device-independent entropy estimation~\cite{Tan2021,KossmannSchwonnek2026}, which export exact sum-of-squares (SOS) dual certificates verified independently of the numerical solver (Appendix~\ref{app:bff}).

\section{Ideal Key Rates and Loss Scaling}\label{sec:protocols}

To compare $\rPCHSH$, $\rPhase$, and $\rHybrid$ quantitatively, we introduce a noisy-GHZ target implementation and derive the exact ideal conference-key rate governing the loss scaling of tripartite routed key distribution.

\subsection{Noisy GHZ implementation and test correlations}\label{sec:honest-target}

In the honest target implementation, the source emits a white-noise GHZ state with visibility $\nu\in[0,1]$,
\begin{equation}
 \rho_\nu=\nu\ket{\mathrm{GHZ}}\!\bra{\mathrm{GHZ}}+(1-\nu)\frac{\id_8}{8},
 \qquad
 \ket{\mathrm{GHZ}}=\frac{\ket{000}+\ket{111}}{\sqrt{2}}.
 \label{eq:target-state}
\end{equation}
In our main efficiency sweeps, Alice's detector is held ideal ($\eta_A=1$) while Bob's and Charlie's losses are modeled as independent and outcome-independent, with common nearby efficiency $\eta_{B_S}=\eta_{C_S}=\eta_S$ and remote efficiencies $\eta_B,\eta_C$ (setting $\eta_B=\eta_C=\eta_L$ in symmetric scans). Holding $\eta_A=1$ isolates nearby-branch calibration and differs from bipartite studies varying Alice's and the nearby station's efficiencies jointly~\cite{LeRoy2025}; in Sec.~\ref{sec:numerical-comparison} and Appendix~\ref{app:num-tables} we also verify that certified routing gains persist when $\eta_A<1$.

The honest qubit measurement directions assigned to Table~\ref{tab:protocol-family} are
\begin{equation}
 \begin{aligned}
 A_0&=Z,\qquad A_1=X,\qquad C_0^S=C_0^L=X,\qquad C_1^L=Z,\\
 B_0^r&=\cos\theta_r Z+\sin\theta_r X,\qquad
 B_1^r=\cos\theta_r Z-\sin\theta_r X,\qquad r\in\{S,L\},\\
 B_2^L&=Z,\qquad B_3^L=X.
 \end{aligned}
 \label{eq:honest-settings}
\end{equation}
Thus $(0,2,1)$ measures $ZZZ$ for key generation, $(1,3,0)$ measures $XXX$ for direct phase testing, and Bob's inputs $y\in\{0,1\}$ measure rotated $Z/X$ bases for parity-CHSH tests.

With binary binning $\perpout\mapsto +1$ at nearby stations (and at Alice when $\eta_A<1$), a projective observable $M$ with efficiency $\eta$ has POVM elements
\begin{equation}
 M^{\mathrm{bin}}_{+\vert M}=\eta\frac{\id+M}{2}+(1-\eta)\id,
 \qquad
 M^{\mathrm{bin}}_{-\vert M}=\eta\frac{\id-M}{2},
 \label{eq:near-povm}
\end{equation}
whereas each remote receiver $j\in\{B,C\}$ preserves explicit erasures, giving ternary POVM elements
\begin{equation}
 M^{(j)}_{\pm\vert M}=\eta_j\frac{\id\pm M}{2},
 \qquad
 M^{(j)}_{\perpout\vert M}=(1-\eta_j)\id.
 \label{eq:remote-povm}
\end{equation}
Unless a fixed remote angle is specified (as at the nonideal separation benchmark), we set the matched angles
\begin{equation}
 \theta_S=\arctan\eta_S,
 \qquad
 \theta_L=\arctan\eta_C,
 \label{eq:angle-policy}
\end{equation}
which maximize the honest nearby and remote parity-CHSH scores below.

Assigning values $(+1,-1)$ to binary nearby outcomes and $(+1,-1,0)$ to ternary remote outcomes $(+1,-1,\perpout)$, we define the nearby parity-CHSH score $\beta_S$, remote parity-CHSH score $\beta_L$, and direct remote phase correlator $\phi_L$ by
\begin{align}
 \beta_S&=\frac{1}{2}\!\left(\langle A_1B_0^S C_0^S\rangle+\langle A_0B_0^S\rangle-\langle A_1B_1^S C_0^S\rangle+\langle A_0B_1^S\rangle\right),\label{eq:near-score}\\
 \beta_L&=\frac{1}{2}\!\left(\langle A_1B_0^L C_0^L\rangle+\langle A_0B_0^L\rangle-\langle A_1B_1^L C_0^L\rangle+\langle A_0B_1^L\rangle\right),\label{eq:remote-parity-score}\\
 \phi_L&=\langle A_1B_3^L C_0^L\rangle.\label{eq:remote-phase}
\end{align}
The nearby score $\beta_S$ has local bound $1$ and quantum maximum $\sqrt{2}$. As shown in Appendix~\ref{app:calibration}, $\beta_S$ is algebraically equivalent to a bipartite CHSH inequality across the $A\vert BC$ bipartition using effective composite reflections on $BC$. Maximal violation $\beta_S=\sqrt{2}$ therefore does not require genuine tripartite entanglement or genuine tripartite nonlocality; its role is strictly to certify the incompatibility of Alice's two measurements $A_0$ and $A_1$.

On the honest target with $\eta_A=1$, Eqs.~\eqref{eq:near-score}--\eqref{eq:remote-phase} evaluate to
\begin{equation}
 \beta_S=\nu\eta_S(\cos\theta_S+\eta_S\sin\theta_S),
 \qquad
 \beta_L=\nu\eta_B(\cos\theta_L+\eta_C\sin\theta_L),
 \qquad
 \phi_L=\nu\eta_B\eta_C.
 \label{eq:target-summaries}
\end{equation}
The two contributions to $\beta_L$ scale differently with loss: the $Z$-basis term scales as $\eta_B$, whereas the phase-sensitive parity term scales as $\eta_B\eta_C$, pulling Bob's optimal angle $\theta_L=\arctan\eta_C$ toward $Z$ as Charlie's efficiency drops. Defining the bit-error rate $q=(1-\nu)/2$ and $L(\nu):=1-\hbin(q)$, where $\hbin$ is the binary entropy, the ternary key and phase conditional entropies are
\begin{equation}
 \EC=1-L(\nu)\min\{\eta_B,\eta_C\},
 \qquad
 H(A_1\vert B_3^L,C_0^L)=1-\eta_B\eta_C L(\nu),
 \label{eq:target-entropies}
\end{equation}
since an individual receiver learns Alice's key bit whenever its own detector clicks (probability $\eta_j$), whereas predicting Alice's $X$ outcome from the product of Bob's and Charlie's $X$ outcomes requires both remote detectors to click (probability $\eta_B\eta_C$).

\subsection{Exact ideal conference-key rate}\label{sec:ideal-rates}

Combining the effective bipartite CHSH structure of $\beta_S$ with an entropic uncertainty relation for quantum side information~\cite{Berta2010,Lim2013,TanWolf2024} yields a transparent device-independent secrecy bound for $\rPhase$ and $\rHybrid$. Applying Jordan's lemma to Alice's binary pair $(A_0,A_1)$ links $\beta_S$ to their average basis overlap across qubit blocks; because both the source and Alice are route-blind, the same block decomposition bounds her remote key measurement $A_0$ against Eve and her complementary measurement $A_1$ against Bob and Charlie (Appendix~\ref{app:calibration}). For $1\le\beta_S\le\sqrt{2}$,
\begin{equation}
 H(A_0\vert E)\ge q_{\mathrm{cal}}(\beta_S)-H(A_1\vert B_3^L,C_0^L),
 \qquad
 q_{\mathrm{cal}}(\beta):=1-\log_2\!\left(1+\beta\sqrt{2-\beta^2}\right),
 \label{eq:analytic-entropy}
\end{equation}
interpolating from $q_{\mathrm{cal}}(1)=0$ to $q_{\mathrm{cal}}(\sqrt{2})=1$. While Eq.~\eqref{eq:analytic-entropy} is tight in the ideal limit, reducing the observed statistics to two scalars loses tightness under nearby noise or loss, where we instead use the composite BFF--NPA relaxations of Appendix~\ref{app:bff}.

The physical mechanism behind the ideal conference-key rate follows directly from the two remote tasks. In an ideal key round ($\nu=\eta_S=\eta_A=1$), Bob recovers Alice's $Z$ bit whenever his own detector clicks, regardless of whether Charlie detects a signal; symmetrically for Charlie, reconciliation is governed by the weaker receiver's efficiency $\min\{\eta_B,\eta_C\}$. In a phase-test round, however, neither receiver's $X$ outcome alone predicts Alice's $X$ outcome: their parity product is required, so secrecy certification depends on joint remote detection and scales quadratically as $\eta_B\eta_C$. A matching coherent-erasure attack reproduces all ideal test and key statistics and closes the one-way converse.

\begin{theorem}[Exact ideal conference-key rate]\label{thm:ideal-phase}
In the fixed-record one-way setting of Sec.~\ref{sec:framework}, for the ideal target $\nu=\eta_S=\eta_A=1$ and arbitrary remote efficiencies $\eta_B,\eta_C\in[0,1]$, both $\rPhase$ and $\rHybrid$ satisfy
\begin{equation}
 H_{\mathrm{DI}}(\mathbf{P})=\eta_B\eta_C,
 \label{eq:ideal-entropy}
\end{equation}
attained by a compatible coherent-erasure attack. Their exact conference-key rate (understood to be nonnegative) is
\begin{equation}
 K_{\rPhase,\mathrm{ideal}}^\rightarrow=K_{\rHybrid,\mathrm{ideal}}^\rightarrow=\eta_B\eta_C+\min\{\eta_B,\eta_C\}-1.
 \label{eq:ideal-rate}
\end{equation}
\end{theorem}

The proof in Appendix~\ref{app:ternary} splits cleanly into achievability and a matching converse. For achievability, $\beta_S=\sqrt{2}$ and Eq.~\eqref{eq:target-entropies} insert into Eq.~\eqref{eq:analytic-entropy} to give $H(A_0\vert E)\ge\eta_B\eta_C$, which combined with $\EC=1-\min\{\eta_B,\eta_C\}$ achieves Eq.~\eqref{eq:ideal-rate}. For the upper bound, Eve intercepts each remote arm before the remote settings are chosen via a coherent erasure isometry that forwards the qubit with probability $\eta_j$ and retains it (sending a vacuum flag) with probability $1-\eta_j$. Whenever at least one remote subsystem is lost (probability $\gamma=1-\eta_B\eta_C$), Eve learns Alice's $Z$ bit completely, whereas when both arrive she learns nothing, attaining $H(A_0\vert E)=\eta_B\eta_C$. Telescoping the information-theoretic converse against the weaker receiver's erasure channel ($\alpha=\min\{\eta_B,\eta_C\}$) proves that even arbitrary Alice preprocessing cannot exceed $\alpha-\gamma=\eta_B\eta_C+\min\{\eta_B,\eta_C\}-1$. Because the same coherent-erasure attack also reproduces the tilted parity tests of $\rHybrid$, those extra tests cannot increase the ideal rate beyond $\rPhase$, although they substantially strengthen nonideal bounds.

For symmetric links ($\eta_B=\eta_C=\eta_L$), Eq.~\eqref{eq:ideal-rate} is strictly positive if and only if
\begin{equation}
 \eta_L>\eta_{\mathrm{th}}:=\frac{\sqrt{5}-1}{2}\approx 0.618,
 \label{eq:golden-threshold}
\end{equation}
a remote detection threshold of approximately $61.8\%$, while unequal links require $\eta_{\min}>1/(1+\eta_{\max})$. We emphasize that $\eta_{\mathrm{th}}$ is the exact threshold of the fixed-record one-way task, not a universal bound for unrestricted two-way DICKA.

This exact rate also clarifies how direct tripartite routing compares with assembling a conference key from bipartite links, a resource trade-off studied across photonic and pair-entangled quantum networks~\cite{Pickston2023,Trushechkin2026}. Under the idealized single-source comparison considered here, time-sharing two ideal bipartite routed DIQKD links (each with rate $2\eta_L-1$ and symmetric threshold $50\%$~\cite{Lim2013,LeRoy2025}) yields an ideal conference-key rate of $\frac{1}{2}(2\eta_L-1)=\eta_L-1/2$. Comparing $\eta_L^2+\eta_L-1$ with $\eta_L-1/2$ reveals an exact crossover at $\eta_L=1/\sqrt{2}\approx 70.7\%$: although bipartite time-sharing tolerates slightly higher loss between $50\%$ and $70.7\%$, direct tripartite routing strictly outperforms bipartite time-sharing for every $\eta_L>1/\sqrt{2}$, doubling the asymptotic throughput to $1$ bit per round as $\eta_L\to 1$.

\section{Nonideal Security Separation and Protocol Performance}\label{sec:results}

We now demonstrate that nearby observations strictly change the conference-key security guarantee in nonideal regimes, identify the tripartite phase correlations that block eavesdropping, and evaluate protocol trade-offs across loss, source noise, erasure recording, and imperfect detection at Alice.

\subsection{Security separation from nearby tests}\label{sec:routing-secrecy}

To test whether nearby observations can turn a provably insecure complete remote behavior into a secure conference key, we compare an explicit attack-backed remote-only upper bound ($K_{\mathrm{remote}}^\rightarrow=0$) against a verified routed dual certificate ($K_{\mathrm{cert}}>0$) for the exact same remote statistics $P_L$.

In the ideal limit, $\rPhase$ already displays a sharp separation: without nearby data, its complete remote $X/Z$ behavior admits a fully local model with independent erasures in which Eve knows Alice's key bit completely (Appendix~\ref{app:phase-local}), giving $K_{\mathrm{remote}}^\rightarrow=0$, whereas adding maximal nearby calibration lifts the rate to Theorem~\ref{thm:ideal-phase}.

A far stronger separation holds for the full $\rHybrid$ protocol, including its Bell-sensitive remote parity tests, under both source noise and imperfect nearby detection. At the nonideal reference point S1 ($\nu=\eta_S=0.99$, $\eta_A=1$, $\eta_B=\eta_C=0.78$, $\theta_L=\arctan(0.78)$), we construct an explicit convex-combination attack~\cite{Lukanowski2023} reproducing all $288$ conditional probabilities of $P_L$ identically, whose local component lets Eve simulate either legitimate receiver's ternary key channel (Appendix~\ref{app:exact-attack}). Incorporating $P_S$ excludes this attack and certifies a positive rate via a verified $15$-moment nearby--phase BFF dual certificate (Appendix~\ref{app:bff}).

\begin{proposition}[Strict nonideal security separation]\label{prop:noisy-separation}
For the $\rHybrid$ target S1 ($\nu=\eta_S=0.99$, $\eta_A=1$, $\eta_B=\eta_C=0.78$, $\theta_L=\arctan(0.78)$) in the fixed-record one-way setting, the complete remote behavior $P_L$ ($288$ conditional probabilities) alone admits an exact physical attack ruling out positive conference key, whereas combining the same $P_L$ with $P_S$ certifies a strictly positive rate:
\begin{equation}
 K_{\mathrm{remote}}^\rightarrow=0,
 \qquad
 K_{\mathrm{routed}}^\rightarrow\ge K_{\mathrm{cert}}>0.077.
 \label{eq:strict-separation}
\end{equation}
\end{proposition}

\begin{table}[htbp]
\caption{Strict nonideal security separation at S1 ($\nu=\eta_S=0.99$, $\eta_A=1$, $\eta_B=\eta_C=0.78$, $\theta_L=\arctan(0.78)$) in the fixed-record one-way setting (bits per attempted remote key round). The rows contrast an attack-backed converse upper bound ($=0$, despite remote lifted-CHSH violation $1.084>1$) against a certified $15$-moment nearby--phase dual bound ($>0.077$, $m=4$); see Appendix~\ref{app:num-tables} for quadrature sensitivity.}
\label{tab:strict-separation}
\begin{ruledtabular}
\begin{tabular}{>{\raggedright\arraybackslash}p{0.26\linewidth}>{\raggedright\arraybackslash}p{0.34\linewidth}>{\raggedright\arraybackslash}p{0.31\linewidth}}
Observed data & Certified conclusion & Proof method\\
\hline
Complete remote behavior $P_L$ ($288$ probabilities) & $K_{\mathrm{remote}}^\rightarrow = 0$ (no positive guarantee) & Explicit convex-combination attack and receiver simulation\\
Same $P_L$ plus nearby behavior $P_S$ & $H_{\mathrm{cert}}(A_0|E)\ge 0.3327$, $\EC\le 0.2555$, ${K_{\mathrm{cert}}>0.0772}$ & Verified $m=4$ exact sum-of-squares dual certificate
\end{tabular}
\end{ruledtabular}
\end{table}

Table~\ref{tab:strict-separation} summarizes the contrasting proofs on the two sides of Proposition~\ref{prop:noisy-separation}. Because the routed bound in Eq.~\eqref{eq:strict-separation} uses only the $15$ nearby--phase composite moments, it applies simultaneously to $\rPhase$ and $\rHybrid$; incorporating the additional remote tilted parity tests of $\rHybrid$ tightens the certified rate further to $0.080$ at $\eta_L=0.78$ [Fig.~\ref{fig:protocol-comparisons}(b) and Table~\ref{tab:radau-sensitivity}]. Three structural conclusions follow from this nonideal separation:
\begin{enumerate}
\item \emph{Remote Bell nonlocality is insufficient:} Even though $P_L$ admits the receiver-simulating attack (with known-bit fraction $\gamma_0\simeq 0.84>0.78$), Appendix~\ref{app:remote-bell-witness} proves that $P_L$ violates a lifted-CHSH Bell inequality without fair sampling, attaining $S_{C+}/[2P_L(C_0^L=+)]\simeq 1.084>1$. Excluding local remote models therefore does not guarantee conference-key security~\cite{Farkas2021}.
\item \emph{Joint BFF statistics outperform scalar score bounds:} At S1, the two-scalar calibration of Eq.~\eqref{eq:analytic-entropy} yields only $q_{\mathrm{cal}}(\beta_S)-H(A_1\vert B_3^L,C_0^L)\simeq 0.063$ bits, far below $\EC\simeq 0.255$ bits. Retaining the $15$ composite nearby--phase moments in the BFF relaxation instead certifies $H_{\mathrm{cert}}(A_0\vert E)\ge 0.3327$ and $K_{\mathrm{cert}}>0.077$ bits.
\item \emph{Robustness over a continuous nonideal region:} Strict separation does not rely on fine-tuning a single point. Continuing the exact remote attack to lower efficiencies and nearby visibilities and evaluating a single verified $m=2$ global dual affine bound establishes $K_{\mathrm{remote}}^\rightarrow=0$ versus $K_{\mathrm{routed}}^\rightarrow>0.016$ throughout the continuous four-dimensional parameter region $\nu\in[0.9850,0.9912]$, $\eta_S\in[0.999,1]$, $\eta_B,\eta_C\in[0.770,0.780]$ at fixed $\theta_L=\arctan(0.78)$ (Proposition~\ref{prop:continuous-separation}, Appendix~\ref{app:continuous}). Because this continuous proof uses a conservative lower-order ($m=2$) global dual bound rather than the $m=4$ certificate at S1, its certified domain lies at $\eta_S\in[0.999,1]$ and is therefore distinct from a neighborhood of the $\eta_S=0.99$ point S1.
\end{enumerate}

\subsection{Role of tripartite phase correlations}\label{sec:joint-correlations}

Which remote correlations actually protect secrecy once strong nearby calibration and the remote key distribution are fixed? The underlying mechanism is exposed by a simple \emph{route-selective dephasing attack}: whenever the remote route $r=L$ is selected, Eve measures Bob's and Charlie's subsystems in the computational ($Z$) basis before forwarding them, while leaving the nearby branch $r=S$ untouched. This attack gives Eve complete knowledge of Alice's key bit ($H(A_0\vert E)=0$), yet leaves the entire nearby behavior $P_S$, every one- and two-party remote marginal (including all detection efficiencies and coincidences), and the full ternary $ZZZ$ key distribution completely unchanged (fixing $\EC$ identically).

To isolate precisely what this attack disturbs, we parameterize the normalized ternary remote behavior of $\rHybrid$ in the complete $(I,V,D)$ signed and detection moment coordinates, where $V=P_+-P_-$ and $D=P_++P_-$ represent signed outcomes $(+1,-1,0)$ and detection clicks $(1,1,0)$ for $(+1,-1,\perpout)$ (Appendix~\ref{app:ivd-proof}). Evaluating computational-basis dephasing on the target state shows that among all remote $(I,V,D)$ coordinates, the \emph{only} three altered quantities are the three $X$-basis tripartite phase correlators
\begin{equation}
 \mathcal{T}_\phi:=\{T_{1,0,0},\,T_{1,1,0},\,T_{1,3,0}\},
 \qquad
 T_{x,y,z}:=\langle A_x V_{B,y} V_{C,z}\rangle,
 \label{eq:triples-def}
\end{equation}
where $T_{1,0,0}$ and $T_{1,1,0}$ enter the remote parity test and $T_{1,3,0}=\phi_L$ is the direct $XXX$ phase correlator.

In the ideal limit ($\nu=\eta_S=1$, $\eta_B\eta_C>0$), any observation set that omits $\mathcal{T}_\phi$ (whether starting from one- and two-party statistics plus $ZZZ$, or deleting the three coordinate constraints $\mathcal{T}_\phi$ from the complete $(I,V,D)$ moment description) remains compatible with route-selective dephasing and hence has zero secrecy ($H_{\mathrm{DI}}=0$). Conversely, because the baseline already fixes the joint phase-click probability $\tau=\eta_B\eta_C$, adding $T_{1,3,0}=\tau$ (and hence $\mathcal{T}_\phi$) forces the clicked receiver parity to predict Alice's $X$ outcome deterministically, yielding $H(A_1\vert B_3^L,C_0^L)\le 1-\tau$ and restoring the exact ideal secrecy $H_{\mathrm{DI}}=\eta_B\eta_C$ attained by the coherent-erasure attack. Table~\ref{tab:data-ablation} summarizes this four-way comparison. Note that $T_{1,3,0}$ alone already suffices to exclude dephasing in the ideal limit; the comparison identifies the coherence-sensitive remote coordinates without claiming that each correlator is individually necessary or asserting genuine tripartite nonlocality.

\begin{table}[htbp]
\caption{Role of tripartite phase correlations at $\nu=\eta_S=1$ and $\eta_B\eta_C>0$ within the common $\rHybrid$ representation. All four observation sets retain the identical nearby behavior $P_S$ and full remote $ZZZ$ key distribution (fixing $\EC=1-\min\{\eta_B,\eta_C\}$). In the complete $(I,V,D)$ signed/detection moment coordinates of $P_L$, route-selective computational-basis dephasing alters only the three tripartite phase correlators $\mathcal{T}_\phi=\{T_{1,0,0},T_{1,1,0},T_{1,3,0}\}$; the third row deletes those three coordinate constraints from the moment description. Key rates are understood to be nonnegative.}
\label{tab:data-ablation}
\begin{ruledtabular}
\begin{tabular}{>{\raggedright\arraybackslash}p{0.23\linewidth}>{\raggedright\arraybackslash}p{0.27\linewidth}ccc}
Observation set & Remote data retained & Dephasing allowed & Exact $H_{\mathrm{DI}}$ & Exact $K_{\mathrm{DW}}$\\
\hline
Baseline & One- and two-party statistics plus full $ZZZ$ key distribution & Yes & $0$ & $0$\\
Baseline $+$ $\mathcal{T}_\phi$ & Baseline data plus the three tripartite phase correlators $\mathcal{T}_\phi$ & No & $\eta_B\eta_C$ & $\eta_B\eta_C+\min\{\eta_B,\eta_C\}-1$\\
Full minus $\mathcal{T}_\phi$ & Complete $(I,V,D)$ coordinates minus $\mathcal{T}_\phi$ & Yes & $0$ & $0$\\
Full remote data & Complete remote behavior $P_L$ & No & $\eta_B\eta_C$ & $\eta_B\eta_C+\min\{\eta_B,\eta_C\}-1$
\end{tabular}
\end{ruledtabular}
\end{table}

\subsection{Performance under loss, noise, and erasure recording}\label{sec:numerical-comparison}

To map practical trade-offs across $\rPCHSH$, $\rPhase$, and $\rHybrid$, we evaluate certified rates $K_{\mathrm{cert}}$ against symmetric remote efficiency $\eta_L=\eta_B=\eta_C$, nearby efficiency $\eta_S$, source visibility $\nu$, and recording conventions. All nonideal numerical curves are obtained from Level-2 composite BFF--NPA relaxations at four-point right Gauss--Radau order ($m=4$, Appendix~\ref{app:bff}): we derive certified dual affine lower bounds at nine reference efficiencies $\eta_L\in\{0.60,0.65,\dots,1.00\}$ and take their pointwise maximum across $\eta_L$. Because adding observations can only tighten the security bound, every dual bound valid for a remote-only protocol remains valid for its routed counterpart, and bounds valid for $\rPCHSH$ or $\rPhase$ remain valid for $\rHybrid$. Only the ideal ($\nu=\eta_S=1$) curves of $\rPhase$ and $\rHybrid$ use Theorem~\ref{thm:ideal-phase}; all remaining curves are conservative certified lower bounds $K_{\mathrm{cert}}$.

\begin{figure}[b]
 \centering
 \includegraphics[width=\linewidth]{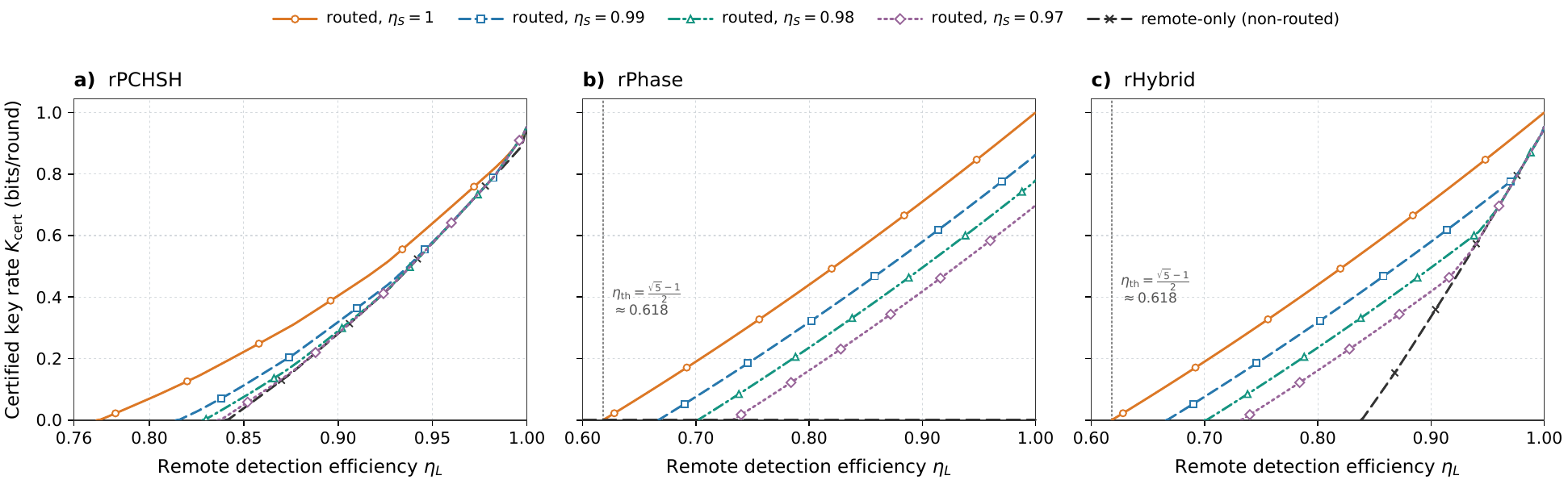}
 \caption{\textbf{Routed versus remote-only certified conference-key rates at unit visibility ($\nu=1$, $\eta_A=1$).} Panels (a)--(c) plot $K_{\mathrm{cert}}$ (bits per attempted remote key round) versus symmetric remote efficiency $\eta_L=\eta_B=\eta_C$ for $\rPCHSH$, $\rPhase$, and $\rHybrid$ across $\eta_S\in\{1,0.99,0.98,0.97\}$, alongside each protocol's matched remote-only benchmark. The ideal ($\eta_S=1$) curves of $\rPhase$ and $\rHybrid$ are exact (Theorem~\ref{thm:ideal-phase}), and the zero remote-only baseline of $\rPhase$ is backed by an exact local attack (Appendix~\ref{app:phase-local}); all other curves are conservative Level-2 ($m=4$) dual lower bounds. Panel (a) zooms in on $\eta_L\in[0.76,1.00]$, and dotted guides mark $\eta_{\mathrm{th}}=(\sqrt{5}-1)/2\approx 0.618$ (critical efficiencies in Table~\ref{tab:numerical-summary}).}
 \label{fig:protocol-rates}
\end{figure}

Figure~\ref{fig:protocol-rates} shows the routing advantage at unit visibility ($\nu=1$) across $\eta_S\in\{1,0.99,0.98,0.97\}$. Across all three protocols, nearby testing lowers the remote efficiency required for positive key compared with the matched remote-only benchmark, with the largest reduction occurring in $\rPhase$ and $\rHybrid$. For $\rPhase$ [Fig.~\ref{fig:protocol-rates}(b)], remote-only key vanishes identically (Appendix~\ref{app:phase-local}), whereas routed testing certifies positive key down to $\eta_{\mathrm{th}}\approx 0.618$ at $\eta_S=1$, shifting upward to $0.668$, $0.702$, and $0.734$ as $\eta_S$ decreases to $0.99$, $0.98$, and $0.97$ (Table~\ref{tab:numerical-summary}). For $\rPCHSH$ [Fig.~\ref{fig:protocol-rates}(a)], routing lowers the critical efficiency from $0.842$ (remote-only) to $0.774$ at $\eta_S=1$, narrowing to $0.816$--$0.838$ for $\eta_S=0.99$--$0.97$. For $\rHybrid$ [Fig.~\ref{fig:protocol-rates}(c)], the routed curve captures the low-efficiency phase advantage while smoothly transitioning at higher $\eta_L$ to tilted-parity and remote-only dual bounds whenever $\eta_S<1$; this crossover between phase-dominated and parity-dominated dual bounds produces the gentle slope change near $\eta_L\approx 0.90$--$0.95$, while the finite quadrature order ($m=4$) and composite reduction set the unit-efficiency bound of $\approx 0.954$ at $\eta_L=1$.

\begin{figure}[t]
 \centering
 \includegraphics[width=\linewidth]{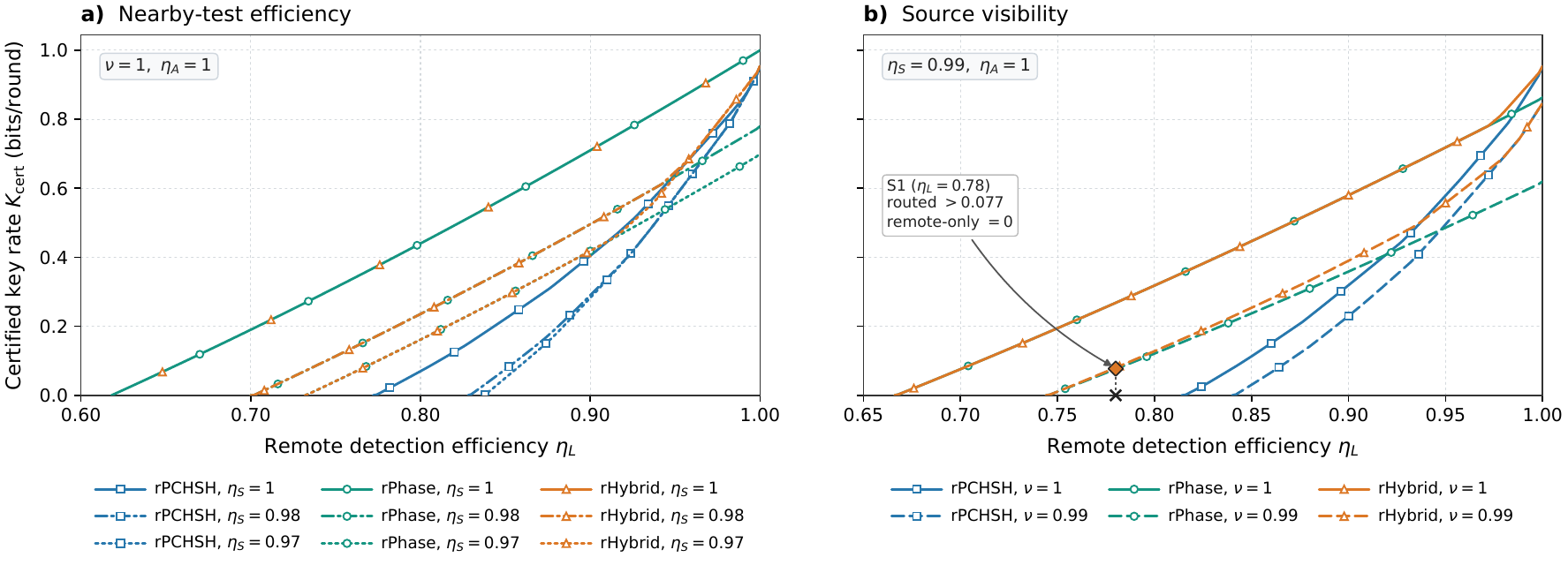}
 \caption{\textbf{Cross-protocol comparison under imperfect nearby detection and source noise ($\eta_A=1$).} Nonideal curves are conservative Level-2 ($m=4$) dual lower bounds, while the ideal $\nu=\eta_S=1$ curves of $\rPhase$ and $\rHybrid$ are exact (Theorem~\ref{thm:ideal-phase}). (a) Unit visibility ($\nu=1$) comparing $\rPCHSH$, $\rPhase$, and $\rHybrid$ across $\eta_S\in\{1,0.98,0.97\}$. (b) Fixed nearby efficiency ($\eta_S=0.99$) comparing $\nu=1$ (solid) and $\nu=0.99$ (dashed). The dotted line at $\eta_L=0.78$ highlights S1 (Proposition~\ref{prop:noisy-separation}, Table~\ref{tab:strict-separation}): the cross marks $K_{\mathrm{remote}}^\rightarrow=0$ from the explicit remote attack, whereas the orange diamond marks the certified $15$-moment nearby--phase bound ($K_{\mathrm{cert}}>0.077$), slightly below the dashed $\rHybrid$ curve ($0.080$) that also incorporates tilted remote parity tests.}
 \label{fig:protocol-comparisons}
\end{figure}

Figure~\ref{fig:protocol-comparisons} compares the three protocols directly. At $\nu=1$ [Fig.~\ref{fig:protocol-comparisons}(a)], direct phase testing ($\rPhase$ and $\rHybrid$) achieves substantially lower critical efficiencies than $\rPCHSH$ at every tested $\eta_S$, while their ideal curves coincide by Theorem~\ref{thm:ideal-phase}. Once $\eta_S<1$, however, imperfect nearby calibration caps the high-efficiency rate of $\rPhase$ (dropping to $0.78$ at $\eta_S=0.98$ and $0.70$ at $\eta_S=0.97$ for $\eta_L=1$), whereas $\rHybrid$ leverages its remote parity tests to recover the higher $0.95$ rate at $\eta_L=1$. Adding source noise at $\eta_S=0.99$ [Fig.~\ref{fig:protocol-comparisons}(b)] shifts all critical efficiencies upward because reducing $\nu$ from $1$ to $0.99$ simultaneously degrades nearby calibration, weakens remote phase correlations, and increases key errors. Across this noisy sweep, $\rHybrid$ maintains the strongest certified performance throughout: near threshold ($\eta_L=0.80$), $\rPCHSH$ certifies $0$ while $\rPhase$ and $\rHybrid$ certify $0.12$ and $0.13$ bits per round; at higher efficiency ($\eta_L=0.90$), the three separate cleanly at $0.23$, $0.36$, and $0.39$ bits per round.

\paragraph{Reconciliation and secrecy gains of erasure flags.}
Whereas the $m=4$ curves above fix ternary remote recording, we isolate the separate reconciliation and secrecy benefits of retaining explicit erasures $\perpout$ over binning $\perpout\mapsto +1$ by comparing three outcome-recording schemes for $\rHybrid$ at $\nu=\eta_S=0.99$ using $m=2$ certificates (Table~\ref{tab:recording-ablation} in Appendix~\ref{app:recording}). Preserving $\perpout$ solely in each receiver's key record while leaving test statistics binary-binned cuts $\EC$ without changing $H_{\mathrm{cert}}(A_0\vert E)$ (at $\eta_L=0.85$, $\EC$ drops from $0.347$ to $0.189$ bits, lifting $K_{\mathrm{cert}}$ from $0$ to $0.036$). Resolving double-click phase parity and erasures in parameter estimation then raises $H_{\mathrm{cert}}(A_0\vert E)$ from $0.225$ to $0.382$ bits, boosting $K_{\mathrm{cert}}$ to $0.193$ at $\eta_L=0.85$ and certifying positive key ($0.036$ versus $0$) at $\eta_L=0.78$.

\paragraph{Robustness to imperfect detection at Alice.}
Because binary binning $\perpout\mapsto +1$ at Alice preserves the exact projector algebra of Eq.~\eqref{eq:si-bff-optimization}, the $m=4$ dual affine bounds certified at $\eta_A=1$ remain globally valid for $\eta_A<1$ and directly yield conservative lower bounds for both the routed and remote-only baselines when paired with the reconciliation cost $\EC$ computed directly from Eq.~\eqref{eq:near-povm}. As summarized in Table~\ref{tab:numerical-summary}(b) (Appendix~\ref{app:num-tables}), substantial routing gains persist when Alice's detector is imperfect: at $\nu=1$ and $\eta_A=\eta_S=0.99$, routed $\rHybrid$ certifies $0.129$, $0.255$, and $0.392$ bits per round at $\eta_L=0.80$, $0.85$, and $0.90$ (compared with certified remote-only lower bounds of $0$, $0$, and $0.220$), and even when all three imperfections act simultaneously ($\nu=\eta_A=\eta_S=0.99$), routing still certifies $0.121$ and $0.256$ bits at $\eta_L=0.85$ and $0.90$ (versus certified remote-only lower bounds of $0$ and $0.159$).

\section{Discussion}\label{sec:discussion}

We investigated tripartite device-independent conference key agreement in a routed Bell architecture across three protocols ($\rPCHSH$, $\rPhase$, and $\rHybrid$) sharing a nearby parity-CHSH test and explicit remote erasure outcomes. In the asymptotic i.i.d.\ collective-attack setting with fixed ternary raw records and one-way post-processing from Alice, the nearby test calibrates Alice's route-blind measurements without requiring genuine tripartite nonlocality. On the remote branch, tripartite phase correlations block route-selective dephasing, and both full and single-receiver partial short-range quantum models preclude positive conference key. For ideal GHZ correlations, the interplay between joint phase detection and independent single-receiver decoding fixes the exact key rate of $\rPhase$ and $\rHybrid$. This gives a symmetric remote threshold of $(\sqrt{5}-1)/2\approx 61.8\%$ and outperforms time-shared bipartite routed links above $1/\sqrt{2}\approx 70.7\%$. Under source noise and nearby loss, $\rPhase$ gives the lowest remote thresholds while $\rPCHSH$ is more resilient at high $\eta_L$. The hybrid protocol $\rHybrid$ combines both advantages, and nearby observations can turn a Bell-nonlocal yet provably insecure remote behavior into a certified positive rate.

Although routing substantially lowers remote detection requirements and retains positive gains when Alice's detector is also imperfect, the certified rates remain sensitive to source visibility and nearby losses. Implementing a fast, low-loss active switch for two remote arms together with high-visibility multiphoton GHZ generation is experimentally more demanding than in bipartite routed DIQKD~\cite{LeRoy2025}. Because the reported rates are normalized per attempted remote key round, assessing practical network throughput also requires accounting for the routing probability, test-round overhead, and switch insertion loss. Even so, this loss asymmetry matches metropolitan networks in which Alice, the untrusted source, the switch, and high-efficiency calibration detectors are co-located at a central station while Bob and Charlie connect over lossier optical links.

Several concrete directions remain for future work. Within the one-way setting, noisy preprocessing and measurements optimized jointly for imperfect detectors at all stations could relax the local efficiency and visibility requirements. Going beyond the fixed-record one-way setting, schemes with receiver feedback or two-way advantage distillation could bypass receiver simulation and surpass the $61.8\%$ ideal threshold. It would also be natural to extend the analysis to $N$-party networks and architectures with independent switches for each user~\cite{Kossmann2025}. Such settings introduce mixed-route rounds that probe partial-SRQ boundaries directly, while clarifying how the competition between joint phase loss and single-receiver decoding scales with network size and explicit switch imperfections. Finally, because our certified dual bounds are linear in the observed statistics, they provide natural linear building blocks for constructing min-tradeoff functions in generalized entropy accumulation~\cite{ArnonFriedman2018,Dupuis2020,Metger2024}, analogous to bipartite routed DIQKD~\cite{LeRoy2025} and complementary to recent coherent-attack multipartite constructions~\cite{Chakraborty2026}, pointing toward composable finite-key security against coherent attacks.

\section*{Data availability}

All data supporting this study are publicly available at \url{https://github.com/Inori0519/routedDICKA}.

\section*{Code availability}

All code used in this study is publicly available at \url{https://github.com/Inori0519/routedDICKA}.

\section*{Acknowledgments}
This work was supported by the National Natural Science Foundation of China (Grant Nos.~62671305, 62201252, and 12475028), Anhui Provincial Natural Science Foundation (No.~2308085MA26), and the Fundamental Research Funds for the Central Universities (Nos.~NS2025030, NL2026011, and WK9990000125). The authors acknowledge Stefano Pironio, Edwin Peter Lobo, and Valerio Scarani for helpful discussions.

\section*{Author contributions}
X.K.\ and Y.H.\ conceived the project and designed the research. X.K.\ developed the theoretical framework, performed the analytical and numerical calculations, and drafted the manuscript. X.B., Y.Z., and Y.-Z.Z.\ contributed to the discussion and interpretation of the results and revised the manuscript. Y.H.\ supervised the project, guided the theoretical analysis and security framework, and revised the manuscript. All authors discussed the results and approved the final manuscript.

\section*{Competing interests}
The authors declare no competing financial or non-financial interests.

\appendix
\renewcommand{\thefigure}{\Alph{section}\arabic{figure}}
\renewcommand{\thetable}{\Alph{section}\arabic{table}}
\renewcommand{\theHfigure}{\Alph{section}\arabic{figure}}
\renewcommand{\theHtable}{\Alph{section}\arabic{table}}

\vspace{10pt}
\noindent\rule{\linewidth}{0.4pt}
\vspace{8pt}

\noindent\emph{Appendix guide.} Appendices~\ref{app:ternary}--\ref{app:attack} provide self-contained proofs and certification details: Appendix~\ref{app:ternary} proves the calibration bound, Theorem~\ref{thm:ideal-phase}, and the $\rPhase$ remote-only local model; Appendix~\ref{app:srq} proves the receiver-simulation converse (Lemma~\ref{lem:receiver-simulation}), Proposition~\ref{prop:srq-obstruction}, and the tight binary SRQ tradeoff (Theorem~\ref{thm:srq-tradeoff}, Remark~\ref{rem:srq-tightness}, Fig.~\ref{fig:si-srq-tradeoff}); Appendix~\ref{app:joint-phase} proves Table~\ref{tab:data-ablation} and details erasure recording (Table~\ref{tab:recording-ablation}); Appendix~\ref{app:bff} specifies the composite BFF--NPA relaxations, SOS verification, and summary tables (Tables~\ref{tab:model-specs}--\ref{tab:numerical-summary}); and Appendix~\ref{app:attack} presents the exact remote attack at S1, its lifted-CHSH violation, and the continuous nonideal separation region (Proposition~\ref{prop:continuous-separation}).

\section{Analytical calibration and ideal key-rate proof}\label{app:ternary}

\subsection{Nearby parity calibration}\label{app:calibration}

Dilating the binary nearby measurements $(B_0^S,B_1^S,C_0^S)$ to commuting Hermitian reflections ($[B_y^S,C_0^S]=0$, $(B_y^S)^2=(C_0^S)^2=\id$), define
\begin{equation}
 B_\pm^S:=\frac{B_0^S\pm B_1^S}{2},
 \qquad
 S_0:=B_+^S+B_-^S C_0^S,
 \qquad
 S_1:=B_+^S-B_-^S C_0^S.
 \label{eq:si-effective-reflections}
\end{equation}
Then $S_0$ and $S_1$ are Hermitian reflections ($S_0^2=S_1^2=\id$) that rewrite Eq.~\eqref{eq:near-score} in exact bipartite CHSH form across the $A\vert BC$ cut:
\begin{equation}
 2\beta_S=\langle A_0 S_0+A_0 S_1+A_1 S_0-A_1 S_1\rangle.
 \label{eq:si-chsh-rewrite}
\end{equation}

After a local projective dilation of Alice's binary pair $(A_0,A_1)$ on a separable Hilbert space, Jordan's lemma decomposes $(A_0,A_1)$ into a direct sum (or direct integral) of qubit blocks indexed by $k$ with block projectors $\Pi_k^A$, weights $p_k=\Tr(\Pi_k^A\rho_A)$, and local bases
\begin{equation}
 A_0\vert_k=Z,
 \qquad
 A_1\vert_k=\cos\vartheta_k Z+\sin\vartheta_k X,
 \qquad
 t_k:=\lvert\cos\vartheta_k\rvert\in[0,1].
 \label{eq:si-jordan-blocks}
\end{equation}
Within block $k$, the normalized CHSH score obeys $\beta_{S,k}\le g(t_k):=\sqrt{1+\sqrt{1-t_k^2}}$, which is concave and strictly decreasing on $[0,1]$. Setting $\bar{t}:=\sum_k p_k t_k$, Jensen's inequality and inversion of $g$ yield
\begin{equation}
 \beta_S\le g(\bar{t}),
 \qquad
 \bar{t}\le\beta_S\sqrt{2-\beta_S^2},
 \qquad
 1\le\beta_S\le\sqrt{2}.
 \label{eq:si-overlap-from-score}
\end{equation}
Because the maximum eigenbasis overlap between $A_0\vert_k$ and $A_1\vert_k$ is $(1+t_k)/2$, the entropic uncertainty relation with complementary quantum memories $R$ and $E$~\cite{Berta2010,Lim2013,TanWolf2024} gives
\begin{equation}
 H(A_0\vert E,\Lambda=k)+H(A_1\vert R,\Lambda=k)\ge 1-\log_2(1+t_k),
 \label{eq:si-block-eur}
\end{equation}
where $\Lambda$ records the block index. Because Alice's measurements are route-blind, the same block decomposition applies to the remote rounds, and the route-blind preparation guarantees identical block weights $p_k=\Tr(\Pi_k^A\rho_A)$ on both branches (without assuming Eve commutes with $S_0,S_1$). Providing $\Lambda$ to the memories and measuring $R$ with $(B_3^L,C_0^L)$ gives
\begin{align}
 H(A_0\vert E)&\ge\sum_k p_k H(A_0\vert E,\Lambda=k),\nonumber\\
 \sum_k p_k H(A_1\vert R,\Lambda=k)&\le H(A_1\vert B_3^L,C_0^L,\Lambda)\le H(A_1\vert B_3^L,C_0^L).
 \label{eq:si-data-processing}
\end{align}
Averaging Eq.~\eqref{eq:si-block-eur} over $p_k$ and using convexity of $t\mapsto -\log_2(1+t)$ together with Eq.~\eqref{eq:si-overlap-from-score} establishes Eq.~\eqref{eq:analytic-entropy}:
\begin{equation}
 H(A_0\vert E)\ge 1-\log_2(1+\bar{t})-H(A_1\vert B_3^L,C_0^L)\ge q_{\mathrm{cal}}(\beta_S)-H(A_1\vert B_3^L,C_0^L).
 \label{eq:si-entropy-calibration}
\end{equation}

\subsection{Coherent-erasure attack and one-way converse}\label{app:ideal}

For the ideal target $\nu=\eta_S=\eta_A=1$, maximal nearby violation ($\beta_S=\sqrt{2}$, $q_{\mathrm{cal}}(\sqrt{2})=1$) and Eq.~\eqref{eq:target-entropies} ($H(A_1\vert B_3^L,C_0^L)=1-\eta_B\eta_C$) insert into Eq.~\eqref{eq:si-entropy-calibration} to give $H(A_0\vert E)\ge\eta_B\eta_C$. Combined with $\EC=1-\min\{\eta_B,\eta_C\}$ and one-way direct reconciliation~\cite{DevetakWinter2005}, this achieves the rate $\eta_B\eta_C+\min\{\eta_B,\eta_C\}-1$ in Eq.~\eqref{eq:ideal-rate} for both $\rPhase$ and $\rHybrid$.

To construct the matching attack, start from the ideal GHZ state $\ket{\mathrm{GHZ}}_{ABC}$ with honest Alice and nearby measurements, reproducing $P_S$ identically. On the remote branch ($r=L$), before Bob and Charlie select their settings, Eve applies independent coherent erasure isometries $V_B\otimes V_C$ from each remote qubit $Q_j$ to a qutrit $Q'_j$ (spanned by $\{\ket{0},\ket{1},\ket{\perpout}\}$) and Eve's register $E_j$:
\begin{equation}
 V_j\ket{\psi}_{Q_j}=\sqrt{\eta_j}\,\ket{\psi}_{Q'_j}\ket{\mathrm{pass}}_{E_j}+\sqrt{1-\eta_j}\,\ket{\perpout}_{Q'_j}\ket{\psi}_{E_j},
 \qquad j\in\{B,C\}.
 \label{eq:si-erasure-isometry}
\end{equation}
Bob and Charlie apply projective measurements on $\{\ket{0},\ket{1}\}$ and output $\perpout$ on $\ket{\perpout}$. Tracing out $E_BE_C$ reproduces the exact ternary POVMs of Eq.~\eqref{eq:remote-povm} and matches every remote probability of both $\rPhase$ and $\rHybrid$ identically.

In any retained key round $(x,y,z)=(0,2,1)$, Eve measures her branch flags first. Whenever both qubits pass (probability $\eta_B\eta_C$), her state is independent of $A_0$; whenever at least one qubit is retained (probability $\gamma:=1-\eta_B\eta_C$), measuring that retained qubit in the $Z$ basis reveals Alice's key bit $A_0$ without error. Thus Eve's classical outcome $E_0$ forms an erasure channel on $A_0$ with known-bit probability $\gamma$, attaining $H(A_0\vert E)=\eta_B\eta_C$ and proving Eq.~\eqref{eq:ideal-entropy}.

Now let $R\in\{B_2^L,C_1^L\}$ denote the weaker receiver, whose ternary key record forms an erasure channel on $A_0$ with click probability $\alpha:=\min\{\eta_B,\eta_C\}$. Consider any $n$-round one-way protocol from Alice outputting a key $\mathsf{K}$ of length $\ell_n$ bits from Alice's string $A_0^n$, private randomness, and independent seeds, with public distillation transcript $F$ and disjoint i.i.d.\ test record $G$. Because $G$ is independent of the retained rounds, standard $\varepsilon$-correctness and secrecy (Fano's inequality and Alicki--Fannes continuity) yield the one-way converse~\cite{AhlswedeCsiszar1993,MaurerWolf1999}
\begin{equation}
 \ell_n\le I(\mathsf{K};R^n\vert G,F)-I(\mathsf{K};E_0^n\vert G,F)+o(n).
 \label{eq:si-converse-start}
\end{equation}
Defining $T_i:=(G,F,R^{i-1},E_{0,i+1}^n)$, Csisz\'ar's sum identity gives
\begin{align}
 I(\mathsf{K};R^n\vert G,F)-I(\mathsf{K};E_0^n\vert G,F)
 &=\sum_{i=1}^n\bigl[I(\mathsf{K};R_i\vert T_i)-I(\mathsf{K};E_{0,i}\vert T_i)\bigr]\nonumber\\
 &=(\alpha-\gamma)\sum_{i=1}^n I(\mathsf{K};A_{0,i}\vert T_i).
 \label{eq:si-erasure-converse}
\end{align}
The final equality follows from the chain rule: because $T_i$ excludes both $R_i$ and $E_{0,i}$, the round-$i$ erasure indicators $F_{R,i}$ and $F_{E,i}$ are each independent of $(\mathsf{K},A_{0,i},T_i)$ (even though $F_{R,i}$ and $F_{E,i}$ are correlated within round $i$), giving $I(\mathsf{K};R_i\vert T_i)=\alpha I(\mathsf{K};A_{0,i}\vert T_i)$ and $I(\mathsf{K};E_{0,i}\vert T_i)=\gamma I(\mathsf{K};A_{0,i}\vert T_i)$. Since $0\le I(\mathsf{K};A_{0,i}\vert T_i)\le 1$ bit for every $i$, the right-hand side of Eq.~\eqref{eq:si-erasure-converse} is at most $n(\alpha-\gamma)$ when $\alpha>\gamma$ and nonpositive when $\alpha\le\gamma$. Dividing by $n$ and letting $n\to\infty$ bounds the asymptotic rate above by $\max\{0,\alpha-\gamma\}=\max\{0,\eta_B\eta_C+\min\{\eta_B,\eta_C\}-1\}$, completing the proof of Theorem~\ref{thm:ideal-phase}.

\subsection{Local model for remote phase statistics}\label{app:phase-local}

For any $\nu,\eta_B,\eta_C\in[0,1]$, the complete remote $X/Z$ behavior of $\rPhase$ admits a fully local realization: sample independent sign triples $\mathbf{u}=(u_A,u_B,u_C)$ and $\mathbf{v}=(v_A,v_B,v_C)$ in $\{\pm 1\}^3$ from
\begin{equation}
 p_Z(\mathbf{u})=\frac{\nu}{2}\mathbf{1}\{u_A=u_B=u_C\}+\frac{1-\nu}{8},
 \qquad
 p_X(\mathbf{v})=\frac{1+\nu v_A v_B v_C}{8}.
 \label{eq:si-phase-local-model}
\end{equation}
Each party outputs $u_j$ on $Z$ and $v_j$ on $X$, and Bob and Charlie independently replace their outputs by $\perpout$ with probabilities $1-\eta_B$ and $1-\eta_C$. This matches the noisy-GHZ $ZZZ$ and $XXX$ distributions identically and preserves uniform $X$ marginals in every mixed context, reproducing all $144$ ternary remote probabilities of $\rPhase$. Because Eve can retain $u_A$, $H(A_0\vert E)=0$ and hence $K_{\mathrm{remote}}^\rightarrow=0$ for $\rPhase$ at all $\nu,\eta_B,\eta_C$.

\section{Receiver simulation and short-range quantum bounds}\label{app:srq}
\setcounter{figure}{0}
\setcounter{table}{0}

\subsection{Receiver-simulation converse}\label{app:receiver-sim}

Formally, a rate $R\ge 0$ (in bits per attempted remote key round) is \emph{guaranteed} for an observed behavior $\mathcal{D}$ in the fixed-record one-way setting if there exists a sequence of protocols (indexed by $n$ retained key rounds at $(0,2,1)$, with disjoint i.i.d.\ test record $G$ and key-distillation transcript $F$ generated solely from Alice's string $A_0^n$, private randomness, and independent public seeds) outputting an $\ell_n$-bit key $\mathsf{K}$ ($\liminf_{n\to\infty}\ell_n/n\ge R$) such that: (i) on $\mathcal{D}$, the parameter-estimation acceptance event $\Omega$ satisfies $\Pr[\Omega]\to 1$; and (ii) uniformly over all compatible i.i.d.\ quantum realizations $\mathcal{Q}$ on separable local Hilbert spaces, Bob's and Charlie's individual decoders satisfy $\Pr[\Omega\wedge(\widehat{\mathsf{K}}_B\neq\mathsf{K}\vee\widehat{\mathsf{K}}_C\neq\mathsf{K})]\to 0$ (correctness) and $\frac{1}{2}\Pr[\Omega]\lVert\rho_{\mathsf{K}FGE^n\vert\Omega}-\tau_{\mathsf{K}}\otimes\rho_{FGE^n\vert\Omega}\rVert_1\to 0$ (trace-distance secrecy, where $\tau_{\mathsf{K}}$ is uniform on $\{0,1\}^{\ell_n}$). The rate $K^\rightarrow(\mathcal{D})$ is the supremum of all guaranteed rates $R$.

\begin{lemma}[Receiver simulation]\label{lem:receiver-simulation}
Let $(A,B,E_0)$ be i.i.d.\ raw data where $A$ is Alice's raw key bit, $B$ is a required receiver's ternary key record, and $E_0$ is Eve's classical side information. If there exists a stochastic degrading channel $D$ satisfying
\begin{equation}
 P_{B\vert A}(b\vert a)=\sum_e D(b\vert e)P_{E_0\vert A}(e\vert a),
 \label{eq:si-degrading}
\end{equation}
then $K^\rightarrow(\mathcal{D})=0$ in the fixed-record one-way setting. For conference key agreement, simulating either Bob or Charlie suffices.
\end{lemma}

\begin{proof}
Condition on the announced inputs, sampling indices, and independent seeds. Because rounds are i.i.d.\ and test rounds are disjoint from retained key rounds, $G$ is independent of $(A^n,B^n,E_0^n)$. Applying $D^{\otimes n}$ to $E_0^n$, Eve produces a synthetic record $\widetilde{B}^n$. Since $\mathsf{K}$ and $F$ depend solely on $A^n$, Alice's local randomness, and independent seeds, Eq.~\eqref{eq:si-degrading} gives
\begin{equation}
 P_{\mathsf{K},F,G,\widetilde{B}^n}=P_{\mathsf{K},F,G,B^n}.
 \label{eq:si-simulation-transcript}
\end{equation}
Running that receiver's decoder on $(\widetilde{B}^n,F,G)$ therefore recovers $\mathsf{K}$ with the exact same success probability as the legitimate receiver, contradicting secrecy whenever a growing key is decoded with vanishing error and acceptance probability tending to $1$.
\end{proof}

\begin{proof}[Proof of Proposition~\ref{prop:srq-obstruction}]
In any SRQ realization (Definition~\ref{def:srq}), Eve retains the parent outcome $E_0=\omega$ and applies $D(b\vert\omega):=p_B(b\vert 2,\omega)$, matching Bob's ternary key channel via Eq.~\eqref{eq:srq-long}. Lemma~\ref{lem:receiver-simulation} immediately gives $K^\rightarrow(\mathbf{P})=0$. The identical argument holds if only a single receiver (Bob or Charlie) is generated via a short-range parent measurement and classical response, establishing the partial-SRQ corollary in Sec.~\ref{sec:srq}.
\end{proof}

\subsection{Analytical SRQ witness tradeoff}\label{app:srq-witness}

For this auxiliary diagnostic only, coarse-grain remote nondetections via $\perpout\mapsto +1$ and denote the resulting binary remote observables by bars: $\overline{B}_0^L,\overline{B}_1^L,\overline{C}_0^L$. After deterministic refinement of $p_B,p_C$ in Eq.~\eqref{eq:srq-long}, these are commuting binary reflections derived from $\{N_\omega\}$. Define
\begin{align}
 P_{0,r}&:=\frac{1}{2}\!\left(\langle A_1 B_0^r C_0^r\rangle+\langle A_0 B_0^r\rangle\right),\qquad
 P_{1,r}:=\frac{1}{2}\!\left(-\langle A_1 B_1^r C_0^r\rangle+\langle A_0 B_1^r\rangle\right),\nonumber\\
 \beta_S&=P_{0,S}+P_{1,S},\qquad
 \overline{W}_L^{(\lambda)}:=\lambda P_{0,L}+P_{1,L},\qquad 0\le\lambda\le 1,
 \label{eq:si-lambda-definitions}
\end{align}
evaluating $P_{0,L},P_{1,L}$ on the barred binary observables. The isolated remote witness $\overline{W}_L^{(\lambda)}$ has local bound $1$ for all $\lambda\in[0,1]$.

\begin{theorem}[Binary-coarse-grained SRQ tradeoff]\label{thm:srq-tradeoff}
For any tripartite SRQ realization on separable local Hilbert spaces, after the remote binary coarse-graining $\perpout\mapsto +1$,
\begin{equation}
 \overline{W}_L^{(\lambda)}\le\Phi_\lambda(\beta_S):=\sqrt{\lambda^2+(1-\lambda^2)\!\left(\frac{\beta_S+\sqrt{2-\beta_S^2}}{2}\right)^2},
 \qquad 0\le\lambda\le 1,\quad 1\le\beta_S\le\sqrt{2}.
 \label{eq:si-lambda-bound}
\end{equation}
\end{theorem}

\begin{proof}
Using the effective nearby reflections $S_0,S_1$ of Eq.~\eqref{eq:si-chsh-rewrite} and the Jordan-block decomposition Eq.~\eqref{eq:si-jordan-blocks}, define $a_k:=\frac{1}{2}\lVert A_0\vert_k+A_1\vert_k\rVert$, $b_k:=\frac{1}{2}\lVert A_0\vert_k-A_1\vert_k\rVert$, and $m_k:=\max\{a_k,b_k\}\in[1/\sqrt{2},1]$. Since $a_k^2+b_k^2=1$ and $\lvert\cos\vartheta_k\rvert=t_k=2m_k^2-1$, Cauchy--Schwarz yields the blockwise bound
\begin{equation}
 \beta_{S,k}\le a_k+b_k=m_k+\sqrt{1-m_k^2}=:u(m_k)=g(t_k),
 \label{eq:si-short-block}
\end{equation}
matching the function $g(t_k)$ of Appendix~\ref{app:calibration}.

Because $\overline{B}_0^L,\overline{B}_1^L,\overline{C}_0^L$ commute, they admit joint spectral projectors $Q_{\mu\xi\zeta}:=\frac{1}{8}(\id+\mu\overline{B}_0^L)(\id+\xi\overline{B}_1^L)(\id+\zeta\overline{C}_0^L)$ ($\mu,\xi,\zeta\in\{\pm 1\}$). Within block $k$, expanding $2W_{\lambda,k}=\sum_{\mu,\xi,\zeta}\langle K_{\mu\xi\zeta}^{(k)}\otimes Q_{\mu\xi\zeta}\rangle$ with $K_{\mu\xi\zeta}^{(k)}:=(\lambda\mu+\xi)A_0\vert_k+\zeta(\lambda\mu-\xi)A_1\vert_k$ gives
\begin{equation}
 \max_{\mu,\xi,\zeta}\lVert K_{\mu\xi\zeta}^{(k)}\rVert^2
 \le 2\bigl[1+\lambda^2+(1-\lambda^2)t_k\bigr]
 =4\bigl[\lambda^2+(1-\lambda^2)m_k^2\bigr],
 \label{eq:si-K-norm}
\end{equation}
so $W_{\lambda,k}\le\sqrt{\lambda^2+(1-\lambda^2)m_k^2}$. Extending $\widehat{\Phi}_\lambda(\beta):=1$ for $\beta\le 1$ and $\widehat{\Phi}_\lambda(\beta):=\Phi_\lambda(\beta)$ for $1\le\beta\le\sqrt{2}$, inverting $u(m)$ on $[1/\sqrt{2},1]$ gives $W_{\lambda,k}\le\widehat{\Phi}_\lambda(\beta_{S,k})$ for every block $k$. Parameterizing $\beta(\kappa):=(1+\kappa)/\sqrt{1+\kappa^2}$ for $\kappa\in[0,1]$, direct differentiation yields
\begin{equation}
 \Phi_\lambda(\beta(\kappa))=\sqrt{\frac{1+\lambda^2\kappa^2}{1+\kappa^2}},
 \qquad
 \frac{d^2\Phi_\lambda}{d\beta^2}=-\frac{(1-\lambda^2)(1+\kappa^2)^{3/2}(1+\lambda^2\kappa^3)}{(1-\kappa)^3(1+\lambda^2\kappa^2)^{3/2}}\le 0.
 \label{eq:si-phi-concavity}
\end{equation}
Because $\Phi_\lambda(1)=1$ with nonpositive right derivative at $\beta=1$, $\widehat{\Phi}_\lambda$ is concave on $(-\infty,\sqrt{2}]$, and Jensen's inequality over the block weights $p_k$ gives Eq.~\eqref{eq:si-lambda-bound}.
\end{proof}

\begin{remark}[Analytical tightness via an effectively bipartite SRQ realization]\label{rem:srq-tightness}
The bound $\Phi_\lambda(\beta_S)$ is tight for all $\lambda\in[0,1]$ and $\beta_S\in[1,\sqrt{2}]$. Take the two-qubit Bell state $\ket{\Phi^+}_{AB}=(\ket{00}+\ket{11})/\sqrt{2}$ with trivial Charlie ($C_0^S=+\id$, $C_0^L=-\id$), Alice reflections $A_0=Z$ and $A_1=\cos\vartheta\,Z+\sin\vartheta\,X$ for $\vartheta\in[0,\pi/2]$ with $m:=\cos(\vartheta/2)$, and nearby Bob observables $B_0^S=(A_0+A_1)^T/(2m)$ and $B_1^S=(A_0-A_1)^T/(2\sqrt{1-m^2})$ (taking $B_1^S=X$ at $\vartheta=0$), achieving $\beta_S=u(m)$. On the remote branch, let Bob measure a single parent observable $D:=[(1+\lambda)A_0+(1-\lambda)A_1]^T/\lVert(1+\lambda)A_0+(1-\lambda)A_1\rVert$ and output its outcome for both inputs ($\overline{B}_0^L=\overline{B}_1^L=D$). This SRQ realization yields $\overline{W}_L^{(\lambda)}=\frac{1}{2}\lVert(1+\lambda)A_0+(1-\lambda)A_1\rVert=\sqrt{\lambda^2+(1-\lambda^2)m^2}=\Phi_\lambda(\beta_S)$. Because saturation requires only a Bell pair and a deterministic third party, this binary witness reflects the effective $A\vert BC$ structure rather than genuine tripartite nonlocality.
\end{remark}

\begin{figure}[t]
 \centering
 \includegraphics[width=0.68\linewidth]{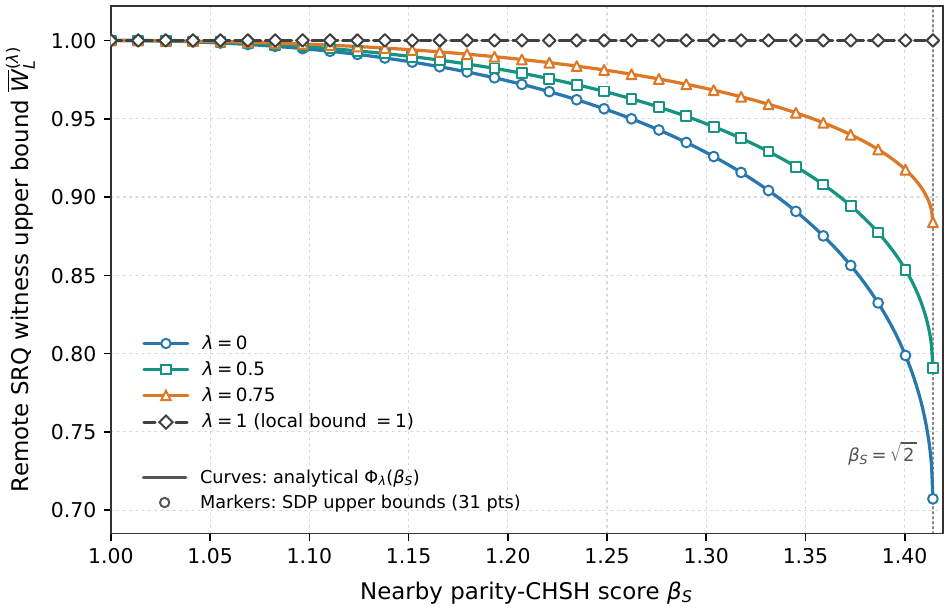}
 \caption{\textbf{Cross-check of the binary-coarse-grained SRQ tradeoff in Theorem~\ref{thm:srq-tradeoff}.} Smooth curves show the analytical upper envelope $\Phi_\lambda(\beta_S)$ of Eq.~\eqref{eq:si-lambda-bound} for $\lambda\in\{0,0.5,0.75,1\}$ (with $\Phi_1\equiv 1$ matching the local bound); hollow markers overlay $31$ numerical SDP upper-bound points per $\lambda$ (maximum deviation $\le 1.2\times 10^{-4}$). This tradeoff serves as an auxiliary binary diagnostic and does not enter the BFF entropy bounds.}
 \label{fig:si-srq-tradeoff}
\end{figure}

At $\beta_S=\sqrt{2}$, Theorem~\ref{thm:srq-tradeoff} reduces to $\overline{W}_L^{(\lambda)}\le\sqrt{(1+\lambda^2)/2}<1$ for all $\lambda<1$. Figure~\ref{fig:si-srq-tradeoff} cross-checks $\Phi_\lambda(\beta_S)$ against $31$ numerical SDP upper bounds per $\lambda$ (maximum deviation $\le 1.2\times 10^{-4}$), consistent with Remark~\ref{rem:srq-tightness}.

\section{Phase correlations and erasure recording}\label{app:joint-phase}
\setcounter{figure}{0}
\setcounter{table}{0}

\subsection{Dephasing invariance and ideal secrecy}\label{app:ivd-proof}

For each ternary remote outcome in $(+1,-1,\perpout)$, the operators $V:=P_+-P_-$ and $D:=P_++P_-$ together with $\id$ form a complete linear basis via $P_\pm=(D\pm V)/2$ and $P_\perpout=\id-D$. Tensor products of Alice's $\{\id,A_x\}$ with Bob's $\{\id,V_{B,y},D_{B,y}\}$ and Charlie's $\{\id,V_{C,z},D_{C,z}\}$ parameterize the normalized $\rHybrid$ remote behavior without loss of information (after eliminating redundant marginals fixed by no-signaling).

In the route-selective dephasing attack of Sec.~\ref{sec:joint-correlations}, Eve applies a computational-basis ($Z$) parent measurement to Bob's and Charlie's systems exclusively on $r=L$, retaining its outcome together with a classical label for the GHZ/white-noise mixture (decomposed in the computational basis). This reveals $A_0$ completely ($H(A_0\vert E)=0$) while preserving $P_S$, all one- and two-party remote coordinates, and the entire $ZZZ$ key distribution. Evaluating remote $Z$-dephasing on $\rho_\nu$ shows that among all remote $(I,V,D)$ coordinates, the only three changed values are $\mathcal{T}_\phi=\{T_{1,0,0},T_{1,1,0},T_{1,3,0}\}$, with shifts
\begin{equation}
 \Delta T_{1,0,0}=\nu\eta_B\eta_C\sin\theta_L,
 \qquad
 \Delta T_{1,1,0}=-\nu\eta_B\eta_C\sin\theta_L,
 \qquad
 \Delta T_{1,3,0}=\nu\eta_B\eta_C.
 \label{eq:coherent-differences}
\end{equation}
Thus both the baseline set and the full $(I,V,D)$ coordinate set with $\mathcal{T}_\phi$ deleted remain compatible with $H_{\mathrm{DI}}=0$ for any $\nu\in[0,1]$.

In the ideal case ($\nu=\eta_S=1$, $\eta_B\eta_C>0$), let $J$ be the joint phase-click event at $(1,3,0)$, whose probability $\tau:=P(J)=\langle D_{B,3}D_{C,0}\rangle=\eta_B\eta_C$ is already fixed in the baseline. Adding $T_{1,3,0}=\langle A_1 V_{B,3} V_{C,0}\rangle=\tau$ forces
\begin{equation}
 P(J,\,A_1 V_{B,3} V_{C,0}=-1)=\frac{P(J)-\langle A_1 V_{B,3} V_{C,0}\rangle}{2}=0,
 \label{eq:si-ideal-phase-saturation}
\end{equation}
so the clicked parity predicts $A_1$ deterministically on $J$, giving $H(A_1\vert B_3^L,C_0^L)\le 1-\tau$. Maximal nearby calibration ($\beta_S=\sqrt{2}$) and Eq.~\eqref{eq:si-entropy-calibration} then enforce $H_{\mathrm{DI}}\ge\eta_B\eta_C$ whenever $\mathcal{T}_\phi$ is retained, while the coherent-erasure attack of Appendix~\ref{app:ideal} attains equality $H_{\mathrm{DI}}=\eta_B\eta_C$, establishing all four rows of Table~\ref{tab:data-ablation}.

\subsection{Reconciliation versus secrecy gains of erasure flags}\label{app:recording}

Merging remote nondetections via $\perpout\mapsto +1$ mixes missing clicks with genuine $+1$ outcomes. On the ideal symmetric target ($\nu=1$, $\eta_B=\eta_C=\eta$), binary binning turns each receiver's key channel into an asymmetric Z-channel and raises the reconciliation cost from $1-\eta$ to
\begin{equation}
 \EC^{\mathrm{bin}}(\eta)=\left(1-\frac{\eta}{2}\right)\hbin\!\left(\frac{1-\eta}{2-\eta}\right).
 \label{eq:si-binary-ec}
\end{equation}
Table~\ref{tab:recording-ablation} separates the reconciliation reduction (B/B $\to$ B/T at fixed $H_{\mathrm{cert}}$) from the secrecy increase (B/T $\to$ T/T at fixed $\EC$) for $\rHybrid$ at $\nu=\eta_S=0.99$ using $m=2$ Level-2 composite certificates.

\begin{table}[htbp]
\caption{Separating the reconciliation and secrecy benefits of explicit erasure recording in $\rHybrid$ at $\eta_A=1$, $\nu=\eta_S=0.99$, $\eta_B=\eta_C=\eta_L$, and $\theta_L=\arctan\eta_L$ ($m=2$ Level-2 composite certificates). Under phase test records, B merges $\perpout\mapsto +1$ whereas T resolves double-click parity and erasure (tilted tests remain binary-projected). Under key records, B merges $\perpout\mapsto +1$ whereas T retains each receiver's ternary record. Displayed $K_{\mathrm{cert}}$ values are computed from unrounded bounds before conservative downward rounding (reconciliation costs rounded up), in bits per attempted remote key round.}
\label{tab:recording-ablation}
\begin{ruledtabular}
\begin{tabular}{cccccc}
$\eta_L$ & Phase test records & Key records & $H_{\mathrm{cert}}(A_0|E)$ & $\EC$ & $K_{\mathrm{cert}}$\\
\hline
$0.78$ & B & B & $0.092$ & $0.438$ & $0$\\
 & B & T & $0.092$ & $0.256$ & $0$\\
 & T & T & $0.291$ & $0.256$ & $0.036$\\
$0.85$ & B & B & $0.225$ & $0.347$ & $0$\\
 & B & T & $0.225$ & $0.189$ & $0.036$\\
 & T & T & $0.382$ & $0.189$ & $0.193$\\
$0.95$ & B & B & $0.546$ & $0.177$ & $0.370$\\
 & B & T & $0.546$ & $0.094$ & $0.453$\\
 & T & T & $0.574$ & $0.094$ & $0.481$
\end{tabular}
\end{ruledtabular}
\end{table}

\section{Numerical BFF--NPA certification and tables}\label{app:bff}
\setcounter{figure}{0}
\setcounter{table}{0}

\subsection{Composite operator relaxation and BFF formulation}\label{app:bff-formulation}

To certify $H_{\mathrm{DI}}(\mathcal{D})$ efficiently in nonideal regimes, we bound secrecy via coarse-grained composite Bob--Charlie projectors while keeping Alice's key measurement unchanged and retaining each receiver's complete ternary record for reconciliation.

\begin{lemma}[Validity of the composite operator relaxation]\label{lem:composite-relaxation}
Let $\mathcal{Q}$ be any quantum realization on separable local Hilbert spaces compatible with $\mathcal{D}=(P_S,P_L)$ under route-blind Alice measurements and joint remote attacks by Eve. Passing to local Naimark projective dilations preserves $\rho_{A_0 E}$ (and hence $H_{\mathcal{Q}}(A_0\vert E)$) and all observed probabilities, with same-route commutation $[B_{b\vert y}^r,C_{c\vert z}^r]=0$. The composite operators $(S_j^+,L_+,L_-,L_\perpout,R_j^+)$ in Eqs.~\eqref{eq:si-composite-near-phase}--\eqref{eq:si-composite-tilted} are therefore Hermitian projectors ($L_+L_-=0$, $L_++L_-+L_\perpout=\id$) commuting with Alice's projectors $A_x^+$, while remote projectors $O_L\in\mathcal{O}_L$ commute with Eve's auxiliary operators $Z_{a,i}$ (with no commutation assumed between $S_j^+$ and either $O_L$ or $Z_{a,i}$). Because dropping unused correlations and relaxing Bob--Charlie locality can only enlarge the feasible set of Eq.~\eqref{eq:si-bff-optimization}, any valid BFF lower bound $H_{\mathrm{BFF}}(\mathcal{C}(\mathcal{D}))$ on the composite statistics $\mathcal{C}(\mathcal{D})$ obeys
\begin{equation}
 H_{\mathrm{DI}}(\mathcal{D})=\inf_{\mathcal{Q}\sim\mathcal{D}} H_{\mathcal{Q}}(A_0\vert E)\ge H_{\mathrm{BFF}}\bigl(\mathcal{C}(\mathcal{D})\bigr).
 \label{eq:si-composite-safety}
\end{equation}
\end{lemma}

Passing to local projective dilations, the composite nearby parity projectors and loss-resolved remote phase projectors are
\begin{align}
 S_j^+&:=B^S_{+\vert j}C^S_{+\vert 0}+B^S_{+\vert 1-j}C^S_{-\vert 0},\qquad j\in\{0,1\},\nonumber\\
 L_+&:=B^L_{+\vert 3}C^L_{+\vert 0}+B^L_{-\vert 3}C^L_{-\vert 0},\qquad
 L_-:=B^L_{+\vert 3}C^L_{-\vert 0}+B^L_{-\vert 3}C^L_{+\vert 0},\qquad
 L_\perpout:=\id-L_+-L_-.
 \label{eq:si-composite-near-phase}
\end{align}
For the remote tilted parity tests, setting $\overline{B}^L_{+\vert j}:=B^L_{+\vert j}+B^L_{\perpout\vert j}$, $\overline{C}^L_+:=C^L_{+\vert 0}+C^L_{\perpout\vert 0}$, and $\overline{C}^L_-:=C^L_{-\vert 0}$ defines the binary-projected composite projectors
\begin{equation}
 R_j^+:=\overline{B}^L_{+\vert j}\overline{C}^L_++\overline{B}^L_{+\vert 1-j}\overline{C}^L_-,
 \qquad j\in\{0,1\}.
 \label{eq:si-composite-tilted}
\end{equation}
Writing $A_x^+:=A_{+\vert x}$ and letting $\mathcal{O}$ denote the protocol-specific projector subset in Table~\ref{tab:model-specs} (with remote members $\mathcal{O}_L\subseteq\mathcal{O}$), the constrained operator set is
\begin{equation}
 \mathcal{W}_{\mathrm{obs}}:=\{\id,A_0^+,A_1^+\}\cup\{O,\,A_x^+O : O\in\mathcal{O},\;x\in\{0,1\}\},
 \label{eq:si-obs-words}
\end{equation}
fixing each expectation $\langle w\rangle=p_w$; matched remote-only models simply omit $S_0^+,S_1^+$.

At each interior node $t_i\in(0,1)$ ($i=1,\dots,m-1$) of an $m$-point right Gauss--Radau rule ($t_m=1$, weights $w_i>0$), the BFF variational representation~\cite{Brown2021,Brown2024} introduces one non-Hermitian auxiliary operator $Z_{a,i}$ per key outcome $a\in\{\pm 1\}$ and the polynomial
\begin{equation}
 {\cal B}_{t_i}:=\sum_{a\in\{\pm 1\}} A_{a\vert 0}\!\left(Z_{a,i}+Z_{a,i}^\dagger+(1-t_i)Z_{a,i}^\dagger Z_{a,i}\right)+t_i\sum_{a\in\{\pm 1\}} Z_{a,i}Z_{a,i}^\dagger,
 \label{eq:si-bff-polynomial}
\end{equation}
where the final quadratic sum $t_i\sum_a Z_{a,i}Z_{a,i}^\dagger$ lies outside $A_{a\vert 0}$ and is evaluated in the unconditional state. The node infimum is
\begin{equation}
 \begin{aligned}
 s_i(P):=\inf\;&\langle{\cal B}_{t_i}\rangle\\
 \text{subject to}\;&\langle w\rangle=p_w\qquad(w\in\mathcal{W}_{\mathrm{obs}}),\\
 &A_x^+=(A_x^+)^\dagger=(A_x^+)^2,\qquad O=O^\dagger=O^2\quad(O\in\mathcal{O}),\\
 &L_+L_-=0,\qquad L_++L_-+L_\perpout=\id\quad(\text{when }L_\pm\in\mathcal{O}),\\
 &[A_x^+,O]=[A_x^+,Z_{a,i}]=[O_L,Z_{a,i}]=0\qquad(O\in\mathcal{O},\;O_L\in\mathcal{O}_L),\\
 &\lVert Z_{a,i}\rVert\le\alpha_i,\qquad \alpha_i\ge\frac{3}{2}\max\!\left\{\frac{1}{t_i},\,\frac{1}{1-t_i}\right\}.
 \end{aligned}
 \label{eq:si-bff-optimization}
\end{equation}
No commutation is imposed between $S_j^+$ and either $O_L$ or $Z_{a,i}$, because the two routes represent alternative uses of the same physical systems; distinct remote settings likewise do not commute. Setting $f_i:=w_i/(t_i\ln 2)$ and $c_m:=\sum_{i=1}^{m-1}f_i$ (handling $t_m=1$ analytically), any globally valid affine lower bounds $\ell_i(P)\le s_i(P)$ combine into the certified entropy bound (understood to be nonnegative)
\begin{equation}
 H(A_0\vert E)\ge H_{\mathrm{BFF}}(P):=c_m+\sum_{i=1}^{m-1}f_i\,\ell_i(P).
 \label{eq:si-bff-bridge}
\end{equation}

\subsection{Moment relaxation and exact SOS dual certificates}\label{app:sos-certificates}

We relax Eq.~\eqref{eq:si-bff-optimization} via an enriched Level-2 noncommutative moment hierarchy~\cite{NPA2007,NPA2008,Pironio2010} whose monomial basis $v$ consists of reduced degree-at-most-two monomials containing at most one auxiliary operator, enriched by $A_x^+ O_L Z_a$ and $A_x^+ O_L Z_a^\dagger$ for $O_L\in\mathcal{O}_L$. The four operator norm constraints $g_{a,1}:=\alpha_i^2\id-Z_{a,i}^\dagger Z_{a,i}\succeq 0$ and $g_{a,2}:=\alpha_i^2\id-Z_{a,i}Z_{a,i}^\dagger\succeq 0$ ($a\in\{\pm 1\}$, indexed by $j\in\{1,\dots,4\}$) are enforced through localizing matrices over localizing vectors $u_j$ comprising the identity plus single physical projectors (specifications in Table~\ref{tab:model-specs}). Primal--dual SDP searches are performed in MOSEK with relative-gap, primal-feasibility, and dual-feasibility tolerances of $10^{-7}$.

\begin{table}[htbp]
\caption{Specifications of the Level-2 composite BFF--NPA relaxations. Constrained-moment counts include normalization and $\langle A_0^+\rangle,\langle A_1^+\rangle$, while moment-matrix dimensions count reduced operator monomials (degree-at-most-two monomials containing at most one auxiliary operator, enriched by $A_x^+O_LZ_a$ and $A_x^+O_LZ_a^\dagger$ for remote projectors $O_L$). Each interior Gauss--Radau node imposes four localizing matrices ($\alpha_i^2\id-Z_{a,i}^\dagger Z_{a,i}$ and $\alpha_i^2\id-Z_{a,i}Z_{a,i}^\dagger$ for $a=\pm 1$) with integer norm bounds $\alpha_i=(5)$ for $m=2$, $(10,5)$ for $m=3$, and $(17,4,8)$ for $m=4$.}
\label{tab:model-specs}
\begin{ruledtabular}
\begin{tabular}{llccccc}
Protocol & Setting & Composite projectors $\mathcal{O}$ & Constrained moments & Moment matrix & Localizing matrices & SDP variables\\
\hline
$\rPCHSH$ & Routed & $S_0^+, S_1^+, R_0^+, R_1^+$ & $15$ & $81$ & $4\times 7$ & $1,664$\\
$\rPCHSH$ & Remote-only & $R_0^+, R_1^+$ & $9$ & $49$ & $4\times 5$ & $314$\\
$\rPhase$ & Routed & $S_0^+, S_1^+, L_+, L_-$ & $15$ & $79$ & $4\times 7$ & $1,444$\\
$\rPhase$ & Remote-only & $L_+, L_-$ & $9$ & $47$ & $4\times 5$ & $190$\\
$\rHybrid$ & Routed & $S_0^+, S_1^+, L_+, L_-, R_0^+, R_1^+$ & $21$ & $127$ & $4\times 9$ & $3,998$\\
$\rHybrid$ & Remote-only & $L_+, L_-, R_0^+, R_1^+$ & $15$ & $87$ & $4\times 7$ & $1,084$
\end{tabular}
\end{ruledtabular}
\end{table}

To ensure that every lower bound is rigorous and independent of numerical solver tolerances, each dual SDP solution is converted into exact positive semidefinite rational Gram matrices $G_j\succeq 0$ verified via the SOS identity
\begin{equation}
 {\cal B}_{t_i}-\sum_{w\in\mathcal{W}_{\mathrm{obs}}} c_{i,w}\operatorname{Re}(w)
 =v^\dagger G_0 v+\sum_{j=1}^4\sum_{p,q}(G_j)_{pq}\,u_{j,p}^\dagger g_j u_{j,q}+R_i,
 \label{eq:si-certificate-identity}
\end{equation}
where the exact rational residual $R_i=\sum_w r_{i,w}\operatorname{Re}(w)$ is bounded conservatively by $\langle R_i\rangle\ge-\sum_w\lvert r_{i,w}\rvert\alpha_i^{d_Z(w)}=:-\delta_i$ using $\lVert O\rVert\le 1$ and $\lVert Z_{a,i}\rVert\le\alpha_i$ (with $d_Z(w)$ counting auxiliary factors in $w$). Positivity of the SOS terms in Eq.~\eqref{eq:si-certificate-identity} certifies the globally valid affine inequality $\ell_i(P):=\sum_{w\in\mathcal{W}_{\mathrm{obs}}} c_{i,w} p_w-\delta_i\le s_i(P)$ for every state and operator realization obeying the declared algebra, independently of MOSEK and of the target point used during search.

All nonideal curves in Figs.~\ref{fig:protocol-rates} and~\ref{fig:protocol-comparisons} are generated from exact $m=4$ dual affine bounds derived at nine reference efficiencies $\eta_L\in\{0.60,0.65,\dots,1.00\}$ by taking their pointwise maximum at each quadrature node on a uniform grid ($\Delta\eta_L=0.002$), accounting conservatively for quadrature-node and residual rounding errors. Every plotted point is therefore a direct evaluation of globally valid dual inequalities rather than an interpolation of SDP optima.

\subsection{Quadrature sensitivity and performance tables}\label{app:num-tables}

Table~\ref{tab:radau-sensitivity} checks stability of the S1 lower bound across Gauss--Radau orders $m\in\{2,3,4\}$ for the $79$-monomial, $15$-moment nearby--phase relaxation. All three orders certify strictly positive rates ($0.0296$, $0.0657$, and $0.0772$ bits per round). Table~\ref{tab:radau-sensitivity} checks finite quadrature-order sensitivity at the fixed Level-2 basis rather than NPA-hierarchy convergence; because every bound comes from a verified finite-level SOS dual certificate, higher NPA levels can only tighten (never invalidate) the certified rates.

\begin{table}[htbp]
\caption{Gauss--Radau quadrature-order sensitivity at S1 ($\nu=\eta_S=0.99$, $\eta_A=1$, $\eta_B=\eta_C=0.78$, $\theta_L=\arctan(0.78)$) using the $79$-monomial, $15$-moment nearby--phase Level-2 relaxation and common ternary reconciliation cost $\EC\le 0.25543$ bits per round. Every row comes from a verified exact sum-of-squares dual certificate (conservative downward rounding). Adding the remote tilted parity tests in $\rHybrid$ further raises the certified rate at $\eta_L=0.78$ to $0.0802$.}
\label{tab:radau-sensitivity}
\begin{ruledtabular}
\begin{tabular}{cccc}
Radau order $m$ & Interior nodes & $H_{\mathrm{cert}}(A_0|E)$ & $K_{\mathrm{cert}}$\\
\hline
$2$ & $1$ & $0.2850$ & $0.0296$\\
$3$ & $2$ & $0.3211$ & $0.0657$\\
$4$ & $3$ & $0.3327$ & $0.0772$
\end{tabular}
\end{ruledtabular}
\end{table}

Table~\ref{tab:numerical-summary} compiles representative critical detection efficiencies from Figs.~\ref{fig:protocol-rates} and~\ref{fig:protocol-comparisons} [panel (a)] together with direct dual-bound evaluations for imperfect detection at Alice ($\eta_A<1$) [panel (b)]. Because binary binning $\perpout\mapsto +1$ at Alice preserves the exact projector algebra of Eq.~\eqref{eq:si-bff-optimization}, the $m=4$ dual affine bounds certified at $\eta_A=1$ remain globally valid for $\eta_A<1$ and directly yield conservative certified routing gains, even under simultaneous source noise, nearby loss, and imperfect detection at Alice.

\begin{table}[htbp]
\caption{Representative numerical certification summary ($m=4$ Level-2 composite dual bounds). Top: critical remote detection efficiency $\eta_L^{\mathrm{crit}}$ (on the $0.002$-spaced evaluation grid) and unit-efficiency rate $K_{\mathrm{cert}}(1)$ for representative parameter regimes in Figs.~\ref{fig:protocol-rates} and~\ref{fig:protocol-comparisons} at $\eta_A=1$; entries marked $\eta_{\mathrm{th}}$ denote the exact threshold $(\sqrt{5}-1)/2\simeq 0.618$ of Theorem~\ref{thm:ideal-phase}. Bottom: direct evaluations of the same $m=4$ global dual affine bounds (certified at $\eta_A=1$) for both routed and remote-only $\rHybrid$ under imperfect detection at Alice ($\eta_A<1$, binary binning $\perpout\mapsto +1$), with $\EC$ computed directly from the binned target distribution of Eq.~\eqref{eq:near-povm}. Displayed $K_{\mathrm{cert}}$ values are computed from unrounded bounds before conservative downward rounding (reconciliation costs rounded up), in bits per attempted remote key round.}
\label{tab:numerical-summary}
\begin{ruledtabular}
\begin{tabular}{lcccccc}
\multicolumn{7}{c}{\textbf{(a) Critical detection efficiencies $\eta_L^{\mathrm{crit}}$ and unit-efficiency rates $K_{\mathrm{cert}}(1)$ ($\eta_A=1$)}}\\[2pt]
 & \multicolumn{2}{c}{$\rPCHSH$} & \multicolumn{2}{c}{$\rPhase$} & \multicolumn{2}{c}{$\rHybrid$}\\
\cmidrule(lr){2-3}\cmidrule(lr){4-5}\cmidrule(lr){6-7}
Parameter regime & $\eta_L^{\mathrm{crit}}$ & $K_{\mathrm{cert}}(1)$ & $\eta_L^{\mathrm{crit}}$ & $K_{\mathrm{cert}}(1)$ & $\eta_L^{\mathrm{crit}}$ & $K_{\mathrm{cert}}(1)$\\
\hline
Routed, $\nu=1$, $\eta_S=1$ & $0.774$ & $0.954$ & $0.618$ ($\eta_{\mathrm{th}}$) & $1.000$ & $0.618$ ($\eta_{\mathrm{th}}$) & $1.000$\\
Routed, $\nu=1$, $\eta_S=0.99$ & $0.816$ & $0.954$ & $0.668$ & $0.863$ & $0.668$ & $0.954$\\
Routed, $\nu=1$, $\eta_S=0.98$ & $0.830$ & $0.954$ & $0.702$ & $0.779$ & $0.702$ & $0.954$\\
Routed, $\nu=1$, $\eta_S=0.97$ & $0.838$ & $0.954$ & $0.734$ & $0.700$ & $0.734$ & $0.954$\\
Remote-only, $\nu=1$ & $0.842$ & $0.954$ & --- & $0$ & $0.840$ & $0.954$\\
Routed, $\nu=0.99$, $\eta_S=0.99$ & $0.842$ & $0.847$ & $0.746$ & $0.620$ & $0.746$ & $0.847$\\
\hline\\[-7pt]
\multicolumn{7}{c}{\textbf{(b) Robustness under imperfect detection at Alice ($\rHybrid$, $\eta_A<1$, $m=4$ dual bounds)}}\\[2pt]
Parameters $(\nu,\eta_A,\eta_S)$ & $\eta_L$ & $H_{\mathrm{cert}}^{\mathrm{routed}}$ & $\EC$ & $K_{\mathrm{cert}}^{\mathrm{routed}}$ & $K_{\mathrm{cert}}^{\mathrm{remote}}$ & Gain\\
\hline
$(1.00,\,0.99,\,0.99)$ & $0.80$ & $0.361$ & $0.233$ & $0.129$ & $0$ & $+0.129$\\
$(1.00,\,0.99,\,0.99)$ & $0.85$ & $0.439$ & $0.185$ & $0.255$ & $0$ & $+0.255$\\
$(1.00,\,0.99,\,0.99)$ & $0.90$ & $0.528$ & $0.137$ & $0.392$ & $0.220$ & $+0.172$\\
$(0.99,\,0.99,\,0.99)$ & $0.85$ & $0.337$ & $0.217$ & $0.121$ & $0$ & $+0.121$\\
$(0.99,\,0.99,\,0.99)$ & $0.90$ & $0.427$ & $0.171$ & $0.256$ & $0.159$ & $+0.097$\\
$(1.00,\,0.98,\,0.98)$ & $0.85$ & $0.254$ & $0.211$ & $0.044$ & $0$ & $+0.044$
\end{tabular}
\end{ruledtabular}
\end{table}

\clearpage
\section{Remote-only attack and continuous separation region}\label{app:attack}
\setcounter{figure}{0}
\setcounter{table}{0}

\subsection{Exact remote attack at S1}\label{app:exact-attack}

Set $\nu_0=0.99$, $\eta_B=\eta_C=\eta_0=0.78$, and $\theta_0=\arctan(0.78)$. Let $P_L^{\mathrm{ref}}:=P_L^{\nu_0,\eta_0,\eta_0}(\theta_0)$ be the complete ternary remote behavior of $\rHybrid$ at S1 ($288$ conditional probabilities), and let $Q_{\mathrm{GHZ}}:=P_L^{1,1,1}(\theta_0)$ denote the lossless GHZ remote behavior at the same settings. Using a convex-combination attack~\cite{Lukanowski2023}, we decompose $P_L^{\mathrm{ref}}$ as
\begin{equation}
 P_L^{\mathrm{ref}}=q_0 Q_{\mathrm{GHZ}}+\sum_{j=1}^{123} w_j D_j,
 \qquad q_0+\sum_{j=1}^{123} w_j=1,
 \qquad q_0,w_j>0,
 \label{eq:si-exact-attack}
\end{equation}
where each $D_j$ is a deterministic local behavior with strictly positive weight $w_j>0$. The full convex decomposition and its exact symbolic verification (confirming that all $123$ local weights are strictly positive, $\ge 4.87\times 10^{-5}$, and that Eq.~\eqref{eq:si-exact-attack} reproduces all $288$ conditional probabilities identically) are provided in the public repository. The GHZ weight is $q_0\simeq 0.1620$ (so $\gamma_0:=1-q_0\simeq 0.8380>\eta_0$), and the local component is balanced on Alice's key output: $\sum_{j=1}^{123} w_j D_j^A(a\vert 0)=\gamma_0/2$ for $a\in\{\pm 1\}$.

Retaining the component label and predetermined local outcomes while recording $\perpout$ on the GHZ component gives Eve an erasure channel on $A_0$ with known-bit probability $\gamma_0>\eta_0$. Setting $k:=\eta_0/\gamma_0<1$ and $\epsilon:=(1-\nu_0)/2$, Eve applies a degrading channel $D$ that preserves $\perpout$, and on each known bit outputs a click with probability $k$ (flipped with probability $\epsilon$) and $\perpout$ with probability $1-k$. For either receiver $R\in\{B_2^L,C_1^L\}$, the simulated output $\widetilde{R}$ satisfies
\begin{equation}
 P(\widetilde{R}=a\vert A_0=a)=\eta_0(1-\epsilon),
 \qquad
 P(\widetilde{R}=-a\vert A_0=a)=\eta_0\epsilon,
 \qquad
 P(\widetilde{R}=\perpout\vert A_0=a)=1-\eta_0,
 \label{eq:si-degrading-target}
\end{equation}
matching the receiver's ternary key channel identically. Lemma~\ref{lem:receiver-simulation} therefore proves $K_{\mathrm{remote}}^\rightarrow=0$, while combining $P_L^{\mathrm{ref}}$ with $P_S$ yields the verified $m=4$ certificate $H_{\mathrm{cert}}(A_0\vert E)\ge 0.3327$, $\EC\le 0.2555$, and $K_{\mathrm{cert}}>0.0772$ (Table~\ref{tab:radau-sensitivity}), proving Proposition~\ref{prop:noisy-separation}.

\subsection{Remote Bell nonlocality}\label{app:remote-bell-witness}

Despite admitting the receiver-simulating attack above, $P_L^{\mathrm{ref}}$ is Bell-nonlocal without fair sampling. Assigning Bob's erasure to $+1$ for this witness only, define the lifted-CHSH expression conditioned on Charlie's positive click at $z=0$:
\begin{equation}
 S_{C+}:=\sum_{a,b\in\{\pm 1\}} ab\bigl[P_L(a,b,+\vert 0,0,0)+P_L(a,b,+\vert 1,0,0)+P_L(a,b,+\vert 0,1,0)-P_L(a,b,+\vert 1,1,0)\bigr].
 \label{eq:si-lifted-chsh-def}
\end{equation}
Every fully local hidden-variable model obeys $S_{C+}\le 2P_L(C_0^L=+)$, because conditioning any deterministic local strategy on Charlie's fixed-input outcome $C_0^L=+$ yields an Alice--Bob CHSH value bounded by $2$. On $P_L^{\mathrm{ref}}$, we have $P_L(C_0^L=+)=\eta_0/2$ and
\begin{equation}
 \frac{S_{C+}}{2 P_L(C_0^L=+)}=\nu_0\eta_0(\cos\theta_0+\sin\theta_0)=\frac{\nu_0\eta_0(1+\eta_0)}{\sqrt{1+\eta_0^2}}\simeq 1.0838>1,
 \label{eq:si-lifted-ratio}
\end{equation}
confirming that the attacked complete remote behavior is Bell-nonlocal.

\subsection{Continuous nonideal separation region}\label{app:continuous}

We now extend the strict separation of Proposition~\ref{prop:noisy-separation} from the single benchmark point S1 to a continuous four-dimensional nonideal parameter region.

\begin{proposition}[Continuous nonideal security separation]\label{prop:continuous-separation}
For fixed remote angle $\theta_L=\arctan(0.78)$, nearby angle $\theta_S=\arctan\eta_S$, ideal Alice efficiency $\eta_A=1$, and every parameter choice in the continuous four-dimensional parameter region
\begin{equation}
 \nu\in[0.9850,0.9912],
 \qquad
 \eta_S\in[0.999,1],
 \qquad
 \eta_B,\eta_C\in[0.770,0.780],
 \label{eq:si-continuous-box}
\end{equation}
the complete remote behavior $P_L$ admits a receiver-simulating physical attack ($K_{\mathrm{remote}}^\rightarrow=0$ in the fixed-record one-way setting), whereas combining $P_L$ with $P_S$ certifies $K_{\mathrm{routed}}^\rightarrow\ge K_{\mathrm{cert}}>0.016$ via a verified global $m=2$ dual affine bound.
\end{proposition}

\begin{proof}
Set $\theta_0=\arctan(0.78)$ and $\theta_S=\arctan\eta_S$. On the remote-only side, the zero-visibility target ($\nu=0$) factorizes into deterministic local distributions (known-bit fraction $1$). Mixing this local model with Eq.~\eqref{eq:si-exact-attack} for $0\le\nu\le\nu_0$, and mixing Eq.~\eqref{eq:si-exact-attack} with the ideal coherent-erasure attack at $\eta_0$ (known-bit fraction $1-\eta_0^2$) for $\nu_0<\nu\le 1$, matches $P_L^{\nu,\eta_0,\eta_0}(\theta_0)$ with known-bit fraction
\begin{equation}
 \gamma(\nu)=
 \begin{cases}
 1-(\nu/\nu_0)q_0,&0\le\nu\le\nu_0,\\[4pt]
 \displaystyle\frac{1-\nu}{1-\nu_0}\gamma_0+\frac{\nu-\nu_0}{1-\nu_0}(1-\eta_0^2),&\nu_0<\nu\le 1.
 \end{cases}
 \label{eq:si-gamma-continuation}
\end{equation}
Applying independent output thinning with retention probabilities $\eta_B/\eta_0$ and $\eta_C/\eta_0$ reproduces $P_L^{\nu,\eta_B,\eta_C}(\theta_0)$ for all $0<\eta_B,\eta_C\le\eta_0$. Direct evaluation of Eq.~\eqref{eq:si-gamma-continuation} gives $\gamma(0.9912)\simeq 0.7844>0.78$; since $\gamma(\nu)$ is nonincreasing in $\nu$, Eve's known-bit fraction exceeds $\max\{\eta_B,\eta_C\}$ throughout $0<\nu\le 0.9912$ and $0<\eta_B,\eta_C\le 0.78$, so Lemma~\ref{lem:receiver-simulation} enforces $K_{\mathrm{remote}}^\rightarrow=0$ on this region.

On the routed side, we evaluate a single verified $m=2$ global dual affine bound (constructed on the $127$-monomial $\rHybrid$ operator basis of Table~\ref{tab:model-specs} while constraining only the $15$ nearby--phase moments; its exact rational coefficients and Gram factors are provided in the public repository). Substituting the closed-form noisy-GHZ moments from Sec.~\ref{sec:honest-target} yields the explicit bound $H_{\mathrm{ref}}(\nu,\eta_S,\eta_B,\eta_C)=c_2\bigl[a_0+a_1\eta_S+\nu(a_2\eta_S+a_3\eta_S^3)/\sqrt{1+\eta_S^2}+(a_4+a_5\nu)\eta_B\eta_C\bigr]$ with $c_2=9/(4\ln 2)$ and exact rational constants $(a_0,\dots,a_5)$ supplied in the repository. Because $a_2,a_3,a_5>0$, $a_4+a_5\nu>0$, and $\partial_{\eta_S}H_{\mathrm{ref}}>0$ across $\nu\in[0.9850,0.9912]$ and $\eta_S\in[0.999,1]$, $H_{\mathrm{ref}}$ is strictly increasing in every parameter on the region, while $\EC=1-L(\nu)\min\{\eta_B,\eta_C\}$ is nonincreasing in $(\nu,\eta_B,\eta_C)$ and independent of $\eta_S$. Evaluating the bound conservatively at the worst corner $(\nu,\eta_S,\eta_B,\eta_C)=(0.985,0.999,0.770,0.770)$ certifies $H_{\mathrm{ref}}>0.2952$, $\EC<0.2791$, and $H_{\mathrm{ref}}-\EC>0.0161$ bits per round across the entire four-dimensional parameter region.
\end{proof}

\bibliographystyle{apsrev4-2}
\bibliography{references}

\end{document}